%% file: TIT-V11.tex
\documentclass[journal, 12pt, draftclsnofoot, onecolumn]{IEEEtran}

\input{preamble}

\title{Second-Order Detectability of Local Channel Perturbations with Random Codebooks}
\author{Long Chen and Daming Cao
\thanks{Corresponding author: Daming Cao.}
}
\date{June 2026}

\begin{document}

\maketitle

\begin{abstract}
Motivated by covert embedding through sparse symbol modifications, we study how uncertainty about the overt message affects detection when the warden knows the codebook. We compare the output mixtures of a full-support finite-alphabet discrete memoryless channel and its $n^{-1/2}$-order perturbation in a fixed direction, both driven by the same codebook of $M_n$ independent draws from a fixed product input distribution. Under second-order codebook scaling $\log M_n = nI + \sqrt{nV}\Phi^{-1}(\epsilon) + O(1)$ around baseline mutual information $I$ with information variance $V > 0$, the expected total variation distance converges to an explicit Gaussian limit $F(\epsilon) = T(\epsilon) + D(\epsilon)$ with an $O(\log n / \sqrt{n})$ remainder, where $\epsilon \in (0,1)$ indexes the normalized rate offset. The components separate the discrepancy remaining after averaging low-information-density codeword contributions from the codeword-wise discrepancy in the high-information-density region. Weighted one-shot bounds give finite-blocklength Gaussian approximations with the same limit, retaining joint and output-conditioned fluctuations of information density and the perturbation score. The limit is nonincreasing in $\epsilon$ and recovers the codeword-wise and output-marginal detection costs at its endpoints. Structured perturbations yield linear, constant, and plateau-then-decreasing profiles; reversing the direction translates the profile in $\Phi^{-1}(\epsilon)$ without changing its endpoints. Concentration extends the characterization to typical codebooks and yields deterministic codebook sequences with the same limiting distance.
\end{abstract}


\section{Introduction}

Covert communication aims to transmit information while concealing the presence of the transmission from a warden. In classical formulations, the innocent behavior is silence, and the warden distinguishes observations generated by a transmission from those generated by background noise. Fundamental limits and finite-blocklength characterizations have been developed for Gaussian and discrete memoryless channels~\cite{BashGoeckelTowsley2013,YuWeiLuo2021,Bloch2016Covert,TahmasbiBloch2019}. When overt communication is already active, the objective is instead to conceal additional information embedded into that transmission~\cite{ArumugamBloch2019,KibloffPerlazaWang2019,KimTa2022}. The overt transmission then provides the baseline for the warden’s detection
test.

In the broadcast model of Arumugam and Bloch~\cite{ArumugamBloch2019}, a common message is sent to the legitimate receiver and the warden, while covert information is embedded by modifying a small fraction of the overt codeword’s symbols. Reliable decoding of the common message gives the warden a reference codeword to detect these modifications. In the second-order rate window considered here, however, the decoding error probability need not vanish, leaving uncertainty about the overt transmission, so we compare the codebook-induced output mixtures over the possible overt messages.

Averaging over the symbol modifications gives an effective channel from the overt symbol to the warden’s observation. For example, independently flipping each binary overt symbol with probability $\rho_n$ gives
\begin{equation}
    \bar W_n(y|x)= (1-\rho_n)W(y|x) + \rho_n W(y|1-x).
\end{equation}
Taking $\rho_n=c/\sqrt n$, with fixed $c>0$, gives $c\sqrt n$ modifications on average and a channel change of order $n^{-1/2}$. The independent flips define a product reference channel for analyzing an embedding code~\cite{ArumugamBloch2019}. More generally, we consider a full-support discrete memoryless channel $W$ on finite alphabets $\mathcal{X}$ and $\mathcal{Y}$ and the local perturbation
\begin{equation}
    \bar W_n(y|x)=W(y|x)+\frac{1}{\sqrt n}W_\theta(y|x),
\end{equation}
where the direction $W_\theta$ is fixed and satisfies $\sum_y W_\theta(y|x)=0$ for every $x$. Moreover, the full support condition (i.e., $W(y|x)>0$ for all $(x,y)$) ensures that $\bar W_n$ is a channel for all sufficiently large $n$.

For a fixed input distribution $P_X$, let $\mathcal C_n=(X^n(1),\ldots,X^n(M_n))$ be a random-coding codebook whose codewords are drawn independently according to the product distribution $P^n_X$. The warden knows the realized codebook, while the transmitted index is uniform and unknown. Averaging over this index under the baseline and perturbed-channel hypotheses gives the output laws induced by the same codebook:
\begin{align}
    Q_{0,\mathcal C_n} &= \frac{1}{M_n} \sum_{m=1}^{M_n} W^n(\cdot|X^n(m)),\\
    Q_{1,\mathcal C_n} &= \frac{1}{M_n} \sum_{m=1}^{M_n} \bar W_n^n(\cdot|X^n(m)).
\end{align}
We study the expected total variation distance
\begin{equation}
    \bar d_{\mathcal C_n} = \mathbb E_{\mathcal C_n} d(Q_{0,\mathcal C_n},Q_{1,\mathcal C_n}).
    \label{intro:tv}
\end{equation}
For each realized codebook, the minimum sum of false-alarm and missed-detection probabilities is $1-d(Q_{0,\mathcal C_n},Q_{1,\mathcal C_n})$. Thus, \eqref{intro:tv} characterizes optimal detection averaged over the codebook ensemble while retaining uncertainty about the overt message under both hypotheses. Furthermore, an embedding scheme inherits the same detection limit when its induced alternative output law approximates the reference mixture $Q_{1,\mathcal C_n}$ with vanishing expected total variation error, as discussed in Remark~\ref{Rmk:embedding}.

Two rate regimes provide natural benchmarks for this comparison. At a fixed codebook rate strictly below $I(P_X,W)$, a common decoder has vanishing ensemble-averaged error under both hypotheses, so the expected detection distance approaches the average codeword-wise distance
\begin{equation}
    \mathbb E_{X^n} d\left(W^n(\cdot|X^n), \bar W_n^n(\cdot|X^n) \right).
\end{equation}
At a fixed rate strictly above $I(P_X,W)$, soft covering~\cite{YagliCuff2019} makes both codebook-induced laws approach their respective product output marginals in expected total variation. The expected detection distance then approaches
\begin{equation}
    d(P_Y^n,P_{Y,n}^n), 
\end{equation}
where $P_Y=P_XW$ and $P_{Y,n}=P_X\bar W_n$. The first benchmark captures detection with a recoverable reference codeword, while the second depends only on the product output marginals.

We examine this transition on the scale of information-density fluctuations by considering the second-order codebook scaling~\cite{PolyanskiyPoorVerdu2010}
\begin{equation}
    \log M_n=nI+\sqrt{nV}\,z_\epsilon+O(1),
\end{equation}    
where $I = I(P_X, W)$ is the baseline mutual information, $V > 0$ is the information variance, and $z_\epsilon = \Phi^{-1}(\epsilon)$ is the normalized codebook-size offset, with $\epsilon \in (0, 1)$ and $\Phi$ denoting the standard normal distribution function. The bounded term absorbs integer rounding, while the input distribution, perturbation direction, and $\epsilon$ remain fixed as $n$ varies. Because the two output mixtures share a realized codebook, their distance depends on how the individual codeword contributions combine under the perturbation in this second-order window. What is the exact detection distance in this transition region? 

The output-marginal benchmark connects this problem to soft covering and channel resolvability, whose foundations were established by Wyner’s soft-covering argument~\cite{Wyner1975CommonInformation} and Han and Verdú’s approximation theory~\cite{HanVerdu1993}. Subsequent work gives nonasymptotic formulas and one-shot bounds~\cite{Hayashi2006Resolvability,LiuCuffVerdu2017}, second-order resolvability results~\cite{WatanabeHayashi2014}, high-probability soft-covering bounds at second-order rates~\cite{Cuff2016SoftCovering}, and exact total-variation soft-covering exponents~\cite{YagliCuff2019}. These results quantify approximation to a prescribed output law.  In the second-order window, however, the approximation errors need not vanish. Separate estimates for the two mixtures then leave undetermined how their discrepancies cancel when the mutual distance is evaluated.

For channel detection with a common codebook, Weinberger and Merhav~\cite{WeinbergerMerhav2017} characterized random-coding error exponents for detection and decoding under different channel laws. Merhav~\cite{Merhav2026SoftCoveringHT} studied hypothesis testing between a random-codebook output law and its product output marginal, including the dependence of the error exponents on the codebook rate. Here the channel alternatives approach each other at order $n^{-1/2}$, while the codebook rate differs from mutual information on the same scale. We determine the resulting constant-order detection distance while retaining the common codebook under both hypotheses.

The analytical difficulty is that total variation takes the absolute value after summing the signed codeword contributions, so a sharp lower bound must control their cancellation. To resolve this, we introduce information-density weight functions that separate contributions smoothed by codebook averaging from those retaining codeword-wise discrepancy. Controlling the cross-cancellation between these components yields matching weighted bounds whose Gaussian approximations share the exact second-order limit:
\begin{equation}
    \lim_{n\to\infty}\bar d_{\mathcal C_n} = F(\epsilon) = T(\epsilon)+D(\epsilon).
\end{equation}
In $T(\epsilon)$, low-information-density contributions are averaged conditional on the output before their absolute discrepancy is evaluated. In $D(\epsilon)$, the absolute discrepancy is retained at the codeword level in the high-information-density region. The Gaussian expressions preserve the joint fluctuations of information density and the perturbation score $W_\theta(y|x)/W(y|x)$, including their conditional means and residual fluctuations given the output. These dependencies determine how the two contributions combine as the codebook-size offset varies, so the transition is generally not a linear interpolation of its endpoint costs. In particular, a nontrivial perturbation can preserve the output marginal while maintaining a positive limiting detection distance throughout the interior second-order window.

The main contributions are as follows.
\begin{enumerate}
    \item We characterize the expected total variation distance in the second-order rate window, obtaining an explicit Gaussian limit $F(\epsilon) = T(\epsilon)+D(\epsilon)$ with error $O(\log n/\sqrt{n})$ under the bounded-remainder scaling. Concentration extends this limit to typical codebooks and establishes the existence of deterministic codebook sequences attaining it.
    \item We derive weighted one-shot upper and lower bounds that control cancellation among the signed codeword contributions. Hard-partition, clipped, and posterior-type weights give three pairs of finite-blocklength upper and lower bounds. Their Gaussian approximations retain both joint and output-conditioned fluctuations and converge to the same limit, with different remainder terms.
    \item We characterize how the perturbation direction shapes the detection transition. The limit is nonincreasing in $\epsilon$ and recovers the codeword-wise and output-marginal detection costs as $\epsilon$ approaches zero and one, respectively, after the blocklength limit. For structured perturbations, closed-form expressions yield linear, constant, and plateau-then-decreasing profiles. Opposite perturbation directions can have identical endpoint costs and different intermediate limits, showing that the endpoints alone do not determine the transition.
\end{enumerate}

Section~\ref{sec:preliminaries} introduces the required channel statistics and weighting operations, and Section~\ref{sec:problem-formulation} specifies the codebook ensemble and detection criterion. Section~\ref{sec:main-results} presents the one-shot bounds, finite-blocklength Gaussian approximations, and limiting characterization. Section~\ref{sec:properties} examines the transition's general properties and concentration over codebooks, while Section~\ref{sec:structured-perturbations} derives closed forms for structured perturbations. Section~\ref{sec:numerical} illustrates the formulas numerically, and Section~\ref{sec:conclusion} concludes the paper.

\subsection{Notation}
Throughout the paper, \(\mathcal X\) and \(\mathcal Y\) denote the finite input and output alphabets. The channel input and output are denoted by \(X\) and \(Y\), with realizations \(x\in\mathcal X\) and \(y\in\mathcal Y\). Let \(P_X\) be a fixed input distribution on \(\mathcal X\), and let \(W:\mathcal X\to\mathcal P(\mathcal Y)\) be a discrete memoryless channel satisfying \(W(y|x)>0\) for all \((x,y)\in\mathcal X\times\mathcal Y\). Throughout, we assume that \((X,Y)\sim P_{XY}\), where \(P_{XY}(x,y)=P_X(x)W(y|x)\). Unless otherwise specified, all expectations, variances, and covariances are evaluated with respect to \(P_{XY}\). For a set \(\mathcal A\), \(\mathbf 1_{\mathcal A}\) denotes its indicator function. For any two finite measures \(P\) and \(Q\) on the same finite
set \(\mathcal Z\), define
\(d(P,Q):=\frac12\sum_{z\in\mathcal Z}|P(z)-Q(z)|\). All logarithms are natural.

\section{Preliminaries}
\label{sec:preliminaries}
The detection limit depends on the joint fluctuations of information density and the perturbation-induced likelihood ratio. We first define these statistics and their conditional means given the output. We then collect the Gaussian variables and weight functions used to separate codebook averaging from codeword-wise discrepancies.

\subsection{Channel Statistics}

Given an input distribution \(P_X\) and a channel \(W\), the corresponding output distribution is defined as
\begin{equation}
    P_Y(y):=\sum_{x\in\mathcal X}P_X(x)W(y|x).
\end{equation}

The information density and the associated channel statistics are defined as follows:
\begin{subequations}
\begin{align}
    i(x;y) &:= \log\frac{W(y|x)}{P_Y(y)},\\
    I &:= \mathbb E\!\left[i(X;Y)\right],\\
    A(X,Y) &:= i(X;Y)-I,\\
    V &:= \operatorname{Var}(A) > 0,\\ 
    a(Y) &:= \mathbb E[A\mid Y],\\
    \sigma_A^2 &:= \mathbb E\!\left[\operatorname{Var}(A\mid Y)\right].
\end{align}
\end{subequations}
Further, under full support, $V > 0$ implies $I > 0$ and $\sigma^2_A > 0$; the proof is given in Lemma~\ref{lem:revised-likelihood} of Appendix~\ref{app:revised-C}.

For all sufficiently large \(n\), we consider the following locally perturbed
channel:
\begin{equation}\label{eq:local-channel-perturbation}
    \bar W_n(y|x) = W(y|x) + \frac{1}{\sqrt n}W_\theta(y|x), \qquad \sum_{y\in\mathcal Y}W_\theta(y|x)=0, \quad \forall x\in\mathcal X.
\end{equation}
The quantities associated with the local channel perturbation are defined as follows:
\begin{subequations}
\begin{align}
    L(x,y)&:=\frac{W_\theta(y|x)}{W(y|x)},\\
    \Lambda_n(x,y)&:=\frac{\bar W_n(y|x)}{W(y|x)}=1+\frac{1}{\sqrt n}L(x,y),\\
    b(Y)&:=\mathbb E\!\left[L\mid Y\right],\\
    J_{XY}&:=\mathbb E[L^2],\\
    J_Y&:=\mathbb E\!\left[b(Y)^2\right],\\
    \sigma_{AL}&:=\mathbb E\!\left[\operatorname{Cov}(A,L\mid Y)\right].
\end{align}
\end{subequations}
\begin{remark}
The zero row sums of $W_\theta$ imply $\mathbb E [L\mid X]=0$, and hence $\mathbb E L=\mathbb E b(Y)=0$. Thus, $J_{XY}$ and $J_Y$ are the variances of the joint and output perturbation scores. Conditioning on $Y$ separates output-driven fluctuations from the remaining uncertainty about the input. In particular,
\begin{align}
    V &= \operatorname{Var}(a(Y))+\sigma_A^2,\\
    J_{XY}&=J_Y+\mathbb E [\operatorname{Var}(L\mid Y)],\\
    \mathbb E [AL] &= \mathbb E [a(Y)b(Y)]+\sigma_{AL}.\label{eqn:AL-dec}
\end{align}
The last identity separates the output covariance from the average conditional covariance $\sigma_{AL}$. This distinction will determine which terms simplify in the structured cases.
\end{remark}

\subsection{Gaussian Variables and CLT}
The Gaussian approximation must retain the dependence among the two statistics and
their conditional means. We therefore define all Gaussian variables through one common
covariance matrix. Furthermore, we use $\xrightarrow{d}$ and $\xrightarrow{\mathbb P}$ to denote convergence in distribution and convergence in probability, respectively.

Let $\{(X_i,Y_i)\}_{i\ge1}$ be independent copies of $(X,Y)\sim P_{XY}$. Let $(G,S,U,B)$ be a zero-mean jointly Gaussian vector with the same covariance matrix as $(A/\sqrt V,L,a(Y),b(Y))$. Its marginal pairs satisfy
\begin{align}
    (G,S)&\sim\mathcal N \left(
        \begin{pmatrix}
            0\\
            0
        \end{pmatrix},
        \begin{pmatrix}
            1 &\dfrac{\mathbb E[AL]}{\sqrt V}\\[1.2ex] 
            \dfrac{\mathbb E[AL]}{\sqrt V} & J_{XY}
        \end{pmatrix}
    \right),\\
    (U,B) &\sim \mathcal N \left(
        \begin{pmatrix}
            0\\
            0
        \end{pmatrix},
        \begin{pmatrix}
            \mathbb E[a(Y)^2] & \mathbb E[a(Y)b(Y)] \\[0.8ex]
            \mathbb E[a(Y)b(Y)] & J_Y
        \end{pmatrix}
    \right).
\end{align}
Define
\begin{equation}
R:=\sqrt V G-U.
\end{equation}
Then $R\sim\mathcal N(0,\sigma_A^2)$,
$R$ is independent of $(U,B)$, and
$\operatorname{Cov}(R,S)=\sigma_{AL}$.

Define the following normalized statistics:
\begin{subequations}\label{eq:normalized-statistics}
\begin{align}
    G_n&:=\frac{1}{\sqrt{nV}}\sum_{i=1}^n A(X_i,Y_i),\label{eq:normalized-statistics-G}\\
    S_n&:=\frac{1}{\sqrt n}\sum_{i=1}^n L(X_i,Y_i),\\
    U_n&:=\frac{1}{\sqrt n}\sum_{i=1}^n a(Y_i),\\
    B_n&:=\frac{1}{\sqrt n}\sum_{i=1}^n b(Y_i),\\
    R_n&:=\frac{1}{\sqrt n}\sum_{i=1}^n\left( A(X_i,Y_i)-a(Y_i)\right).
\end{align}
\end{subequations}

\begin{lemma}[Gaussian Limits]\label{lem:gaussian-limits}
The multivariate central limit theorem yields
\begin{equation}
    (G_n,S_n,U_n,B_n) \xrightarrow{d} (G,S,U,B).
\end{equation}
Moreover, the conditional distribution of $R_n$ given $Y^n$ satisfies
\begin{equation}
    \sup_{t\in\mathbb R} \left| \Pr\{R_n\le t\mid Y^n\} - \Phi\left(\frac{t}{\sigma_A}\right) \right| \xrightarrow{\mathbb P}0,
\end{equation}
where convergence in probability is with respect to $Y^n$.
\end{lemma}
\begin{IEEEproof}
See Appendix~\ref{app:revised-C}.
\end{IEEEproof}

\subsection{Channel Operations and Weight Functions}
For a one-shot weight function \(0\le \alpha(x,y)\le 1\), define the weighted function
\begin{equation}
    W_\alpha(y\mid x) = W(y\mid x)\alpha(x,y).
\end{equation}
The weighted perturbed function \(\bar W_{n,\alpha}\) is defined analogously.

If \(\alpha=\mathbf 1_{\mathcal A}\) for some set \(\mathcal A\subseteq\mathcal X\times\mathcal Y\), we write
\begin{equation}
    W_{\mathcal A}(y\mid x) = W(y\mid x)\mathbf 1\{(x,y)\in\mathcal A\}.
\end{equation}
The function \(\bar W_{n,\mathcal A}\) is defined analogously.

For the \(n\)-letter case, the weight functions \(\alpha_n\) and \(\mathbf 1_{\mathcal A_n}\) are defined on \(\mathcal X^n\times\mathcal Y^n\), and we define
\begin{equation}
    W_{\alpha_n}^{n}(y^n\mid x^n) = W^{\otimes n}(y^n\mid x^n)\alpha_n(x^n,y^n).
\end{equation}
The functions \(W_{\mathcal A_n}^{n}\), \(\bar W_{n,\alpha_n}^{n}\), and \(\bar W_{n,\mathcal A_n}^{n}\) are defined analogously.

This paper uses three types of weight functions. We first define their one-shot forms. Let \(M\) be a positive integer representing the codebook size, and let \(\tau>0\). The hard-partition weight is defined as
\begin{equation}
    \alpha^{\mathrm{hard}}(x,y) = \mathbf 1\{i(x;y)\le \log M-\tau\}.
\end{equation}

The clipped weight is
\begin{equation}
    \alpha^{\mathrm{clip}}(x,y) = \min\left\{ 1, \exp\left[ -\frac12 \bigl(i(x;y)-\log M+\tau\bigr) \right] \right\}.
\end{equation}

For the posterior-type weight, define
\begin{align}
    \lambda(x,y) &:= M e^{-i(x;y)},\\
    \alpha^{\mathrm{post}}(x,y) &= \frac{\lambda(x,y)}{\lambda(x,y)+e^\tau}.
\end{align}

The weights assign greater mass to codeword-output pairs whose information density lies below the codebook-size threshold. These contributions will be controlled through their codebook average. The parameter $\tau$ separates this region from the high-information-density contributions. The hard, clipped, and posterior-type choices differ in how sharply they make this separation.

Next, for the \(n\)-letter setting, define
\begin{equation}
    i(x^n;y^n)= \sum_{k=1}^n i(x_k;y_k).
\end{equation}
The corresponding \(n\)-letter weight functions are obtained from their one-shot counterparts by replacing \(i(x;y)\), \(M\), and \(\tau\) with \(i(x^n;y^n)\), \(M_n\), and \(\tau_n\).

\section{Problem Formulation}
\label{sec:problem-formulation}

To formalize the codebook-induced output distributions introduced above, we specify the random-coding codebook ensemble used in the detection problem. The single-letter notation supports the one-shot bounds, and its product version gives the $n$-letter setting.

First, we define the corresponding single-letter random-codebook notation. For a positive integer \(M\), let
\begin{equation}
    \mathcal C = \bigl(X(1),\ldots,X(M)\bigr)
\end{equation}
denote an indexed random codebook whose codewords are generated independently
according to \(P_X\). Let \(P_{\mathcal C}\) denote the distribution induced
by selecting an index uniformly from \(\{1,\ldots,M\}\):
\begin{equation}
    P_{\mathcal C}(x) = \frac{1}{M} \sum_{m=1}^{M} \mathbf 1\{x=X(m)\}.
\end{equation}

For the corresponding \(n\)-letter setting, we use the second-order codebook scaling
\begin{equation}
    \log M_n=nI+\sqrt{nV}\,z_\epsilon+O(1),
\end{equation}
where \(z_\epsilon=\Phi^{-1}(\epsilon)\), \(0<\epsilon<1\), \(M_n\) is a positive integer, and the bounded term accommodates integer rounding. We define the actual normalized offset by
\begin{equation}\label{eqn:def-zn}
    z_{n,\epsilon}:=\frac{\log M_n-nI}{\sqrt{nV}} = z_\epsilon+\Delta_{n,\epsilon},
\end{equation}
where $\Delta_{n,\epsilon}=O(n^{-1/2})$.

Let
\begin{equation}\label{eqn:n-letter-codebook}
    \mathcal C_n=\bigl(X^n(1),\ldots,X^n(M_n)\bigr)
\end{equation}
denote an indexed random codebook of blocklength \(n\), whose codewords are
generated independently according to \(P_X^n\).
Let \(P_{\mathcal C_n}\) denote the distribution induced by a uniform index on the realized codebook:
\begin{equation}
    P_{\mathcal C_n}(x^n)=\frac{1}{M_n}\sum_{m=1}^{M_n}\mathbf 1\{x^n=X^n(m)\}.
\end{equation}

The output distributions \(Q_{0,\mathcal C_n}\) and \(Q_{1,\mathcal C_n}\) introduced above can equivalently be written as \(P_{\mathcal C_n}W^n\) and
\(P_{\mathcal C_n}\bar W_n^n\), respectively. The ensemble-averaged total variation distance is therefore
\begin{equation}
    \bar d_{\mathcal C_n} := \mathbb E_{\mathcal C_n} d\left( P_{\mathcal C_n}W^n, P_{\mathcal C_n}\bar W_n^n \right).
\end{equation}
The input distribution $P_X$ and perturbation direction $W_\theta$ are fixed throughout. Our objective is to characterize $\bar d_{\mathcal C_n}$ for the random-coding codebook ensemble in~\eqref{eqn:n-letter-codebook}, without optimizing over $P_X$, $W_\theta$, or the codebook construction. 

\begin{remark}[Reference output laws for embedding]\label{Rmk:embedding}

The local channel model connects to embedding schemes through their induced output laws. At each coordinate, replace an overt symbol \(x\) by \(x'\ne x\) with probability \(q(x,x')/\sqrt n\), for fixed coefficients \(q(x,x')\ge0\), and retain \(x\) with the remaining probability. The substitutions are independent across coordinates. For all sufficiently large \(n\), this produces the effective channel \(\bar W_n=W+n^{-1/2}W_\theta\), where
\begin{equation}
    W_\theta(y\mid x) = \sum_{x'\ne x}q(x,x') \bigl[W(y\mid x')-W(y\mid x)\bigr].
\end{equation}
Suppose an embedding construction induces an alternative output law \(\widetilde Q_{1,\mathcal C_n}\) satisfying
\begin{equation}
    \delta_n := \mathbb E_{\mathcal C_n} d(\widetilde Q_{1,\mathcal C_n},Q_{1,\mathcal C_n}) \longrightarrow0.
\end{equation}
The reverse triangle inequality gives
\begin{equation}
    \left|\mathbb E_{\mathcal C_n} d(Q_{0,\mathcal C_n},\widetilde Q_{1,\mathcal C_n}) - \bar d_{\mathcal C_n} \right| \le\delta_n.
\end{equation}
Thus, under the second-order scaling of Theorem~\ref{thm:unified-second-order-limit}, the induced detection distance has approximation error \(O(\log n/\sqrt n)+\delta_n\) relative to \(F(\epsilon)\); in particular, a vanishing reference-law approximation error (\(\delta_n\to 0\)) preserves the limit \(F(\epsilon)\).
\end{remark}

\section{Main results}
\label{sec:main-results}

To establish the exact second-order limit in Theorem~\ref{thm:unified-second-order-limit}, we first bound the detection distance by separating contributions controlled through codebook averaging from those that retain a codeword-wise discrepancy. A general weight function makes this separation without requiring a hard partition. We then apply the one-shot bounds to the product channels and jointly approximate the weighted terms with Gaussian expressions. Their transition remainders vanish under the second-order scaling, yielding the exact limiting distance.

Let $\alpha:\mathcal X\times\mathcal Y\to[0,1]$ be a deterministic weight function, fixed independently of the realized codebook. Define $\mathcal H$, $\beta$, $\mu$, and $\delta_{\mathcal H}$ as in~\eqref{eq:auxiliary-definitions}, with $\delta_{\mathcal H}=0$ when $\mathcal H=\varnothing$.
\begin{subequations}\label{eq:auxiliary-definitions}
\begin{align}
    \mathcal H &:= \left\{ (x,y): i(x;y)\ge \log M+\tau \right\}, \label{eq:high-density-region}\\
    \beta &:= (1-\alpha)\mathbf 1_\mathcal H, \label{eq:beta-definition} \\
    \mu &:= (1-\alpha)\mathbf 1_{\mathcal H^c}, \label{eq:mu-definition}\\
    \delta_\mathcal H &:= \sup_{(x,y)\in \mathcal H}\alpha(x,y). \label{eq:delta-H-definition}
\end{align}
\end{subequations}

Define \(T(\alpha)\), \(D(\beta)\), \(R(\mu)\), \(D(1-\alpha)\), and the corresponding remainder terms as follows:
\begin{subequations}
\begin{align}
    \gamma &:= \sqrt{ \mathbb E_{P_{XY}} \left[ \Lambda_n(X,Y)^2 \right] },\\
    T(\alpha) &:= d\left( P_XW_\alpha, P_X\bar W_{n,\alpha} \right),\\
    D(\beta) &:= \frac12 \mathbb E_{P_{XY}} \left[ \beta(X,Y) \left|1-\Lambda_n(X,Y)\right| \right],\\
    R(\mu) &:= \frac12 \mathbb E_{P_{XY}} \left[ \mu(X,Y) \left|1-\Lambda_n(X,Y)\right| \right],\\
    D(1-\alpha) &:= \frac12 \mathbb E_{P_{XY}}\left[ \bigl(1-\alpha(X,Y)\bigr) \left|1-\Lambda_n(X,Y)\right| \right] = D(\beta)+R(\mu),\\
    \eta_W(\alpha) &:= \frac12 \sqrt{ \frac1M \mathbb E_{P_{XY}} \left[ \alpha(X,Y)^2 \frac{W(Y|X)}{P_Y(Y)} \right] },\\
    \eta_{\bar W_n}(\alpha) &:= \frac12 \sqrt{ \frac1M \mathbb E_{P_{XY}} \left[ \alpha(X,Y)^2 \Lambda_n(X,Y)^2 \frac{W(Y|X)}{P_Y(Y)} \right]}.
\end{align}
\end{subequations}
We use \(T_{\mathcal A}\), \(D_{\mathcal A}\), and \(R_{\mathcal A}\) as shorthand for \(T(\mathbf 1_{\mathcal A})\), \(D(\mathbf 1_{\mathcal A})\), and \(R(\mathbf 1_{\mathcal A})\). 

The term $T(\alpha)$ compares the weighted output laws after averaging over the input. The terms $D(\beta)$ and $R(\mu)$ average codeword-wise absolute discrepancies over the remaining weights. The quantities $\eta_W(\alpha)$ and $\eta_{\bar W_n}(\alpha)$ control fluctuations of the weighted codebook averages, while $\delta_{\mathcal H}$ measures overlap between the averaged and high-density components. 

For the one-shot analysis, we consider a single-letter random codebook $\mathcal C$ and define its expected detection distance as
\begin{equation}
    \bar d_{\mathcal C} := \mathbb E_{\mathcal C} d\left( P_{\mathcal C}W, P_{\mathcal C}\bar W_n \right).
\end{equation}

\begin{theorem}[General One-Shot Bound with a Weight Function]
\label{thm:general-one-shot-bound}

Given \(P_X\), \(W\), \(\bar W_n\), and \(\mathcal C\), we have
\begin{equation} \label{eq:general-one-shot-bound}
    T(\alpha)+D(\beta)-R(\mu)-3e^{-\tau}-2\delta_{\mathcal H}\le 
    \bar d_{\mathcal C} \le T(\alpha) +D(1-\alpha) +\eta_W(\alpha) +\eta_{\bar W_n}(\alpha).
\end{equation}
\end{theorem}
\begin{IEEEproof}
See Appendix~\ref{app:revised-A}.
\end{IEEEproof}

\begin{corollary}[Three Specialized One-Shot Bounds]
\label{cor:lower}
\leavevmode\par
\begin{enumerate}
\item \textbf{Hard partition bound.}
Set
\begin{align}
    \mathcal L &:= \left\{ i\leq \log M-\tau \right\}, \label{eq:low-density-region}\\
    \mathcal B &:= (\mathcal L\cup \mathcal H)^c. \label{eq:boundary-region}
\end{align}

Let $\alpha = \alpha^{\mathrm{hard}}$. Then
\begin{equation}
    T_{\mathcal L} + D_{\mathcal H} - R_{\mathcal B} - 3e^{-\tau}\leq\bar d_{\mathcal C}\leq T_{\mathcal L} + D_{\mathcal H} + R_{\mathcal B} + \frac{1+\gamma}{2}e^{-\tau/2}.
\end{equation}

\item \textbf{Clipped bound.} Let $\alpha = \alpha^{\mathrm{clip}}$. Then 
\begin{equation}
    T(\alpha^{\mathrm{clip}}) + D(1-\alpha^{\mathrm{clip}}) - 2R(\mu ^{\mathrm{clip}})- 5e^{-\tau} \le \bar d_{\mathcal C}\le T(\alpha^{\mathrm{clip}}) + D(1-\alpha^{\mathrm{clip}}) + \frac{1+\gamma}{2}e^{-\tau/2}.
\end{equation}

\item \textbf{Posterior-type bound.} Let $\alpha = \alpha^{\mathrm{post}}$. Then
\begin{align}
    &T(\alpha^{\mathrm{post}}) +D(1-\alpha^{\mathrm{post}}) -2R(\mu^{\mathrm{post}}) -3e^{-\tau} -2e^{-2\tau} \le \bar d_{\mathcal C}\nonumber \\*
    &\qquad\le T(\alpha^{\mathrm{post}}) +D(1-\alpha^{\mathrm{post}}) +\frac{1+\gamma}{4}e^{-\tau/2}.
\end{align}

\end{enumerate}
\end{corollary}
\begin{IEEEproof}
See Appendix~\ref{app:revised-B}.
\end{IEEEproof}

For the $n$-letter setting, the information-density threshold fluctuates on the $\sqrt n$ scale. The weighted terms must therefore be approximated jointly with the channel likelihood ratio. In the averaged term, conditioning on $Y^n$ separates the output fluctuations from the residual information-density fluctuation. The perturbation shifts the latter by $\sigma_{AL}$, leading to the Gaussian expressions below.

Recall $G_n$ from \eqref{eq:normalized-statistics-G} and $z_{n,\epsilon}$ from \eqref{eqn:def-zn}, and let
\begin{align}
    \tau_n &:= 2\log n, \label{eq:tau-r-a}\\
    r_n &:= \frac{\tau_n}{\sqrt{nV}}. \label{eq:tau-r-b}
\end{align}

Then
\begin{equation}
    i(X^n;Y^n)-\log M_n+\tau_n = \sqrt{nV}(G_n-z_{n,\epsilon}+r_n).
\end{equation}

Replacing $z_{n,\epsilon}$ with $z_\epsilon$ in the three $n$-letter weights gives the scalar weight functions
used in the Gaussian approximations:
\begin{align}
    \alpha_{n,\epsilon}^{\mathrm{hard}}(g) &:= \mathbf 1 \left\{ g\le z_\epsilon-r_n \right\},\\
    \alpha_{n,\epsilon}^{\mathrm{clip}}(g) &:= \min \left\{ 1, \exp \left[ -\frac{\sqrt{nV}}{2} (g-z_\epsilon+r_n) \right] \right\},\\
    \alpha_{n,\epsilon}^{\mathrm{post}}(g) &:= \frac{1}{ 1+\exp\left[ \sqrt{nV}(g-z_\epsilon+r_n) \right]},
\end{align}
where $g\in\mathbb R$.

The offset replacement introduces an $O(n^{-1/2})$ error in the Gaussian bounds. We assume $V>0$, which implies $\sigma_A>0$ under full support. Each $O(n^{-1/2})$ term in these bounds denotes a nonnegative remainder bounded by $Cn^{-1/2}$, where $C$ may depend on the fixed channel and
perturbation statistics and the bound for the $O(1)$ codebook-size offset, but not on $n$.

\begin{theorem}[Gaussian Approximation Bounds at Finite Blocklength]
\label{thm:gaussian-n-letter-bounds}
Given the random codebook \(\mathcal C_n\), the channel \(W\), and the locally perturbed channel \(\bar W_n\), the following three Gaussian \(n\)-letter bounds hold for all sufficiently large \(n\).

\begin{enumerate}
\item \textbf{Hard-partition bound.}
\begin{equation}\label{eq:hard-gaussian-n-letter-bound}
    T_n^{\mathrm{hard}}(\epsilon)+ D_n^{\mathrm{hard}}(\epsilon)-R_n^{\mathrm{hard}}(\epsilon)-O\!\left(\frac{1}{\sqrt n}\right)\le\bar d_{\mathcal C_n}\le T_n^{\mathrm{hard}}(\epsilon) + D_n^{\mathrm{hard}}(\epsilon)+R_n^{\mathrm{hard}}(\epsilon)+O\!\left(\frac{1}{\sqrt n}\right),
\end{equation}
where
\begin{align}
    T^{\mathrm{hard}}_{n}(\epsilon) &= \frac12 \mathbb E_{U,B} \left| \Phi\left( \frac{\sqrt V (z_\epsilon-r_n)-U}{\sigma_A} \right) - e^{B-J_Y/2} \Phi\left( \frac{\sqrt V (z_\epsilon-r_n)-U- \sigma_{AL}}{\sigma_A} \right) \right|, \label{eq:T-hard-n} \\[4pt]
    D^{\mathrm{hard}}_{n}(\epsilon) &= \frac12 \mathbb E_{G,S} \left[ \left|1-e^{S-J_{XY}/2}\right| \mathbf 1 \left\{ G\ge z_\epsilon+r_n \right\} \right], \label{eq:D-hard-n}\\[4pt]
    R_n^{\mathrm{hard}}(\epsilon) &= \frac12 \mathbb E_{G,S} \left[\left|1-e^{S-J_{XY}/2}\right| \mathbf 1 \left\{z_\epsilon-r_n<G<z_\epsilon+r_n \right\} \right]= O\left(\frac{\log n}{\sqrt n}
\right).
\label{eq:R-hard-n}
\end{align}

\item \textbf{Clipped bound.}
\begin{equation}
    T_n^{\mathrm{clip}}(\epsilon) + D_n^{\mathrm{clip}}(\epsilon) - 2R_n^{\mathrm{clip}}(\epsilon) - O\left(\frac{1}{\sqrt n}\right) \le \bar d_{\mathcal C_n} \le T_n^{\mathrm{clip}}(\epsilon) + D_n^{\mathrm{clip}}(\epsilon) + O\left(\frac{1}{\sqrt n}\right),
\end{equation}
where
\begin{align}
    T^{\mathrm{clip}}_{n}(\epsilon) &= \frac{1}{2}\, \mathbb E_{U,B} \Biggl| \mathbb E_{R} \left[ \alpha^{\mathrm{clip}}_{n,\epsilon} \left( \frac{U+R}{\sqrt V} \right) \right] - e^{B-J_Y/2} \mathbb E_{R} \left[ \alpha^{\mathrm{clip}}_{n,\epsilon} \left( \frac{U+\sigma_{AL}+R}{\sqrt V} \right) \right] \Biggr|, \label{eq:T-clip-n}\\[4pt]
    D^{\mathrm{clip}}_{n}(\epsilon) &= \frac{1}{2}\, \mathbb E_{G,S} \left[ \left( 1-\alpha^{\mathrm{clip}}_{n,\epsilon}(G) \right) \left| 1-e^{S-J_{XY}/2} \right| \right], \label{eq:D-clip-n} \\[4pt]
    R_n^{\mathrm{clip}}(\epsilon) &= \frac12 \mathbb E_{G,S} \left[ \left( 1-\alpha^{\mathrm{clip}}_{n,\epsilon}(G) \right) \left| 1-e^{S-J_{XY}/2} \right| \right. \nonumber\left. \times \mathbf 1 \left\{ z_\epsilon-r_n<G<z_\epsilon+r_n \right\} \right] \\ 
    &= O\left( \frac{\log n}{\sqrt n} \right).\label{eq:R-clip-n}
\end{align}

\item \textbf{Posterior-type bound.}
\begin{equation}
    T_n^{\mathrm{post}}(\epsilon) + D_n^{\mathrm{post}}(\epsilon) - 2R_n^{\mathrm{post}}(\epsilon) - O\left(\frac{1}{\sqrt n}\right) \le \bar d_{\mathcal C_n} \le T_n^{\mathrm{post}}(\epsilon) + D_n^{\mathrm{post}}(\epsilon) + O\left(\frac{1}{\sqrt n}\right),
\end{equation}
where
\begin{align}
    T^{\mathrm{post}}_n(\epsilon) &= \frac{1}{2}\, \mathbb E_{U,B} \Biggl| \mathbb E_{R} \left[ \alpha^{\mathrm{post}}_{n,\epsilon} \left( \frac{U+R}{\sqrt V} \right) \right] - e^{B-J_Y/2} \mathbb E_{R} \left[ \alpha^{\mathrm{post}}_{n,\epsilon} \left( \frac{U+\sigma_{AL}+R}{\sqrt V} \right) \right] \Biggr|,\label{eq:T-post-n}\\[4pt]
    D^{\mathrm{post}}_{n}(\epsilon) &= \frac{1}{2}\, \mathbb E_{G,S} \left[ \left( 1-\alpha^{\mathrm{post}}_{n,\epsilon}(G) \right) \left| 1-e^{S-J_{XY}/2} \right| \right], \label{eq:D-post-n} \\[4pt]
    R_n^{\mathrm{post}}(\epsilon) &= \frac12 \mathbb E_{G,S} \left[ \left( 1-\alpha^{\mathrm{post}}_{n,\epsilon}(G) \right) \left| 1-e^{S-J_{XY}/2} \right| \mathbf 1 \left\{ G<z_\epsilon+r_n \right\} \right] = O\left( \frac{\log n}{\sqrt n} \right).\label{eq:R-post-n}
\end{align}
\end{enumerate}
\end{theorem}
\begin{IEEEproof}
See Appendix~\ref{app:revised-C}.
\end{IEEEproof}

\begin{remark}
The choice of $\tau_n$ balances the transition remainder against the exponential terms, while any $\tau_n\to\infty$ with $\tau_n=o(\sqrt n)$ preserves $F(\epsilon)$; in particular, $\tau_n=2\log n$ is convenient but not claimed to be optimal at finite blocklength,
and adding $\log n$ to $\log M_n$ shifts the normalized thresholds by $r_n/2=o(1)$ without changing $F(\epsilon)$. 

At finite blocklength, the clipped and posterior-type $D_n$ terms retain soft weights and may include contributions below the hard high-density threshold. We refer to them as weighted codeword-wise terms; their limits are the high-information-density contribution $D(\epsilon)$.
\end{remark}

As the blocklength grows, the transition remainders vanish, and all three weights approach the same information-density cutoff. The upper and lower bounds therefore identify a common limiting distance.

\begin{theorem}[Unified second-order limit]\label{thm:unified-second-order-limit}

Under the second-order scaling of the codebook size, for every fixed $\epsilon\in(0,1)$, the expected total variation distance satisfies
\begin{equation}\label{eq:unified-convergence-rate}
    \mathbb E_{\mathcal C_n} d(P_{\mathcal C_n}W^n,\, P_{\mathcal C_n}\bar W_n^n) = F(\epsilon)+O\left(\frac{\log n}{\sqrt n}\right),
\end{equation}
and
\begin{equation}
    \lim_{n\to\infty} \mathbb E_{\mathcal C_n} d(P_{\mathcal C_n}W^n,\, P_{\mathcal C_n}\bar W_n^n) =F(\epsilon)= T(\epsilon) + D(\epsilon),
\end{equation}
where
\begin{align}
    T(\epsilon) &= \frac12 \mathbb E_{U,B} \left| \Phi\left( \frac{\sqrt V z_\epsilon-U}{\sigma_A} \right) - e^{B-J_Y/2} \Phi\left( \frac{\sqrt V z_\epsilon-U-\sigma_{AL}}{\sigma_A} \right) \right|, \label{eq:T-gaussian-limit}\\[4pt]
    D(\epsilon) &= \frac12 \mathbb E_{G,S} \left[ \left| 1-e^{S-J_{XY}/2} \right| \mathbf 1 \left\{ G\ge z_\epsilon \right\} \right].\label{eq:D-gaussian-limit}
\end{align}
\end{theorem}
\begin{IEEEproof}
See Appendix~\ref{app:revised-D-A}.
\end{IEEEproof}
\begin{remark}
The two terms retain different orders of averaging. In $T(\epsilon)$, the residual information-density fluctuation is averaged conditional on the output before the absolute discrepancy is evaluated. In $D(\epsilon)$, the absolute discrepancy is evaluated at the codeword level before averaging over the high-information-density region. The shift $\sigma_{AL}$ records the change in the conditional information-density fluctuations under the perturbed channel. This distinction explains why the two terms need not combine as a fixed linear interpolation of the endpoint costs.
\end{remark}

To compare opposite perturbation directions at the same baseline rate offset, consider
\begin{equation}
    \bar W_{n,\pm}=W\pm n^{-1/2}W_\theta,
\end{equation}
and let $F_\pm=T_\pm+D_\pm$ denote their limiting profiles in Theorem~\ref{thm:unified-second-order-limit}, with $F_+=F$. Both profiles use the same baseline quantities $I$, $V$, and $z_\epsilon=\Phi^{-1}(\epsilon)$. 

Define
\begin{align}
    A_0 &:= \mathbb E[A(X,Y)L(X,Y)], \label{eq:D-A0}\\
    k_X &:= \frac{A_0}{\sqrt V}.\label{eq:D-kappaX}
\end{align}

\begin{corollary}[Direction reversal]\label{Coro:direction}
Under the assumptions of Theorem~\ref{thm:unified-second-order-limit}, for every $z\in\mathbb R$,
\begin{equation}
    F_-(\Phi(z))=F_+ (\Phi(z+k_X)).\label{eq:reversal-total}
\end{equation}
The identity holds separately for the two components:
\begin{align}
   T_-(\Phi(z))=T_+(\Phi(z+k_X)),\\
   D_-(\Phi(z))=D_+(\Phi(z+k_X)). 
\end{align}
In particular, if $A_0=0$, the two directions have identical limiting profiles at every $\epsilon\in(0,1)$.
\end{corollary}
\begin{IEEEproof}
See Appendix~\ref{app:revised-D-B}.
\end{IEEEproof}
\begin{remark}
Direction reversal therefore changes the horizontal location of the transition in the Gaussian rate coordinate $z$. The displacement is determined by the directional derivative of mutual information, with $P_X$ fixed:
\begin{equation}
    \left.\frac{d}{dt}I(P_X,W+tW_\theta)\right|_{t=0}=A_0.\label{eq:reversal-MI-derivative}
\end{equation}
Consequently,
\begin{equation}
    I(P_X,\bar W_{n,\pm})=I\pm\frac{A_0}{\sqrt n}+O(n^{-1}).\label{eq:reversal-MI-expansion}
\end{equation}
Thus $k_X$ is the mutual-information displacement in the normalized rate coordinate. For $k_X>0$, the negative-direction profile is the positive-direction profile shifted to the left by $k_X$ in $z$; this is not a constant translation in $\epsilon$.    
\end{remark}

\section{Properties of the Detection Bounds and Second-Order Limit}
\label{sec:properties}

This section examines the components of the Gaussian bounds and the behavior of their common limit. We first compare the weighted codeword-wise terms and derive computable formulas for the limiting high-density contribution. We then evaluate and compare the residual terms. Finally, we identify the endpoints and monotonicity of the total limiting distance and use concentration to show that the limit also describes typical codebooks. Furthermore, the relevant proofs are provided in Appendix~\ref{app:revised-E}.

\subsection{Properties of \texorpdfstring{\(D(\epsilon)\)}{D(epsilon)}}\label{sec:properties-of-D}

\subsubsection{Partial Ordering of the \texorpdfstring{\(D_n\)}{Dn} Terms}
\begin{align}
    D_n^{\mathrm{clip}}(\epsilon) &\le D_n^{\mathrm{post}}(\epsilon), \label{eq:D-clip-post-ordering} \\
    D_n^{\mathrm{clip}}(\epsilon) &\le D_n^{\mathrm{hard}}(\epsilon) + R_n^{\mathrm{hard}}(\epsilon). \label{eq:D-clip-hard-ordering}
\end{align}

\subsubsection{Computable Forms of \texorpdfstring{\(D(\epsilon)\)}{D(epsilon)}}

Define
\begin{align}
    v_X &:= J_{XY}-\frac{A_0^2}{V},\label{eq:D-vX}\\
    h(m,v) &:= \mathbb E\!\left[|1-e^Z|\right], \qquad Z\sim\mathcal N(m,v).
\end{align}
Then, we have
\begin{equation}
    h(m,v)=\left\{
    \begin{aligned}
        &1-2\Phi\left(\frac{m}{\sqrt v}\right)+e^{m+v/2}\left[2\Phi\left(\frac{m+v}{\sqrt v}\right)-1\right] && v>0\\
        &|1-e^m| && v=0
    \end{aligned}
    \right..
\end{equation}

Therefore, we obtain
\begin{align}
    D(\epsilon)&=\frac12\mathbb E_{G,S}\left[\left|1-e^{S-J_{XY}/2}\right|\mathbf 1\{G\ge z_\epsilon\}\right]\\ &=\frac12\int_{z_\epsilon}^{\infty}h\left(k_Xg-\frac{J_{XY}}{2},v_X\right)\phi(g)\,dg,
\end{align}
where \(\phi\) denotes the standard normal probability density function.

Assume that \(J_{XY}>0\)\footnote{The case $J_{XY}=0$ is discussed in Appendix~\ref{app:revised-E}.}. Define
\begin{align}
    \rho_X &:= \frac{k_X}{\sqrt{J_{XY}}} = \frac{A_0}{\sqrt{VJ_{XY}}}, \label{eq:D-rhoX} \\
    t_X &:= \frac{\sqrt{J_{XY}}}{2}.\label{eq:D-tX}
\end{align}
Then
\begin{align}
    D(\epsilon)&= 2\Phi(t_X)-1 + \frac12 \left\{ \Phi(z_\epsilon) - \Phi(z_\epsilon-k_X) \right\}\nonumber\\
    &\quad - \Phi_2(z_\epsilon,t_X;\rho_X) + \Phi_2( z_\epsilon-k_X, -t_X; \rho_X ),\label{eq:D-closed-form}
\end{align}
where \(\Phi_2(x,y;\rho)\) denotes the bivariate standard Gaussian distribution function with correlation coefficient \(\rho\). 

The integral representation therefore gives both a numerical evaluation of $D(\epsilon)$ and its dependence on the second-order offset. The same scalar function $h$ also evaluates the finite-blocklength residuals, as shown next.

\subsubsection{Convexity and Concavity Properties}

From the integral representation,
\begin{equation}
    D'(\epsilon) = -\frac12 h\left( k_Xz_\epsilon-\frac{J_{XY}}{2}, v_X \right) \le 0.
\end{equation}
Thus, \(D(\epsilon)\) is monotonically nonincreasing in \(\epsilon\).

If \(k_X=0\), then
\begin{equation}
    D''(\epsilon)=0,
\end{equation}
so \(D(\epsilon)\) is affine, and hence both convex and concave on \((0,1)\).

Next, let \(k_X\neq0\). Then, we have that $D(\epsilon)$ is convex when $\epsilon<\Phi(z_D)$ and $D(\epsilon)$ is concave when $\epsilon>\Phi(z_D)$, where
\begin{equation}
    z_D =
    \begin{cases}
        \dfrac{A_0^2/V-J_{XY}/2}{A_0/\sqrt V}, & v_X>0,\\[2mm]
        \dfrac{k_X}{2}, & v_X=0.
    \end{cases}
\end{equation}
In the singular case \(v_X=0\), \(D(\epsilon)\) is continuously differentiable but not twice differentiable at \(\epsilon=\Phi(z_D)\). Thus, the monotonic decrease of \(D(\epsilon)\) is consistent with its convex-then-concave structure.

\subsection{Computable Forms and Ordering of the \texorpdfstring{\(R_n^\star\)}{Rn-star} Terms}

For \(\star\in\{\mathrm{hard},\mathrm{clip},\mathrm{post}\}\), define
\begin{equation}
    \mu_{n,\epsilon}^{\star}(g) := \left( 1-\alpha_{n,\epsilon}^{\star}(g) \right) \mathbf 1\{g<z_\epsilon+r_n\}.
\end{equation}
The residual terms corresponding to the three constructions can be written in the unified form
\begin{equation}
    R_n^\star(\epsilon) = \frac12 \int_{\mathbb R} \mu_{n,\epsilon}^{\star}(g) h\left( k_Xg-\frac{J_{XY}}2, v_X \right) \phi(g)\,dg. 
\end{equation}
Substituting the corresponding weight functions into the above expression yields explicit computable forms of the three residual terms. A pointwise comparison of the residual weights gives
\begin{equation}
    R_n^{\mathrm{clip}}(\epsilon) \le R_n^{\mathrm{hard}}(\epsilon), \qquad R_n^{\mathrm{clip}}(\epsilon) \le R_n^{\mathrm{post}}(\epsilon).
\end{equation}
Thus, the clipped construction has the smallest residual term, whereas this pointwise comparison does not order the hard-partition and posterior-type residuals. Moreover, these componentwise comparisons do not order the complete finite-blocklength bounds, which also involve different low-information-density terms and remainder constants.

\subsection{Endpoint Values and Monotonicity of \texorpdfstring{\(F(\epsilon)\)}{F(epsilon)}}

The componentwise comparisons above concern the finite-blocklength constructions. We now turn to the endpoint values of the total limiting distance. The unified second-order limit satisfies
\begin{align}
    F(0) &:= \lim_{\epsilon\downarrow0}F(\epsilon) = 2\Phi\left( \frac{\sqrt{J_{XY}}}{2} \right)-1,\\
    F(1) &:= \lim_{\epsilon\uparrow1}F(\epsilon) = 2\Phi\left( \frac{\sqrt{J_Y}}{2} \right)-1. 
\end{align}
Moreover,
\(T(\epsilon)\to0\) and \(D(\epsilon)\to F(0)\) as \(\epsilon\downarrow0\), while \(T(\epsilon)\to F(1)\) and \(D(\epsilon)\to0\) as \(\epsilon\uparrow1\). Thus, \(F(0)\) and \(F(1)\) recover the codeword-wise and output-marginal detection limits, respectively.

By the conditional Jensen inequality,
\begin{equation}
    J_Y = \mathbb E \left[ \mathbb E[L\mid Y]^2 \right] \le \mathbb E[L^2] = J_{XY}, 
\end{equation}
and hence
\begin{equation}
    F(1)\le F(0).
\end{equation}
Equality holds if and only if \(L(X,Y)=b(Y)\) almost surely.

For a fixed blocklength \(n\), let \(\Delta_m=W^n(\cdot\mid X^n(m))-
\bar W_n^n(\cdot\mid X^n(m))\), and define
\begin{equation}
    \bar d_{\mathcal C_n}(M) = \frac12\mathbb E\left\| \frac1M\sum_{m=1}^{M}\Delta_m \right\|_1.
\end{equation}
Take $M+1$ independent copies $\Delta_1,\ldots,\Delta_{M+1}$ of the signed vector defined above. For $j=1,\ldots,M+1$, define $\Delta^{(-j)}:=M^{-1}\sum_{i\ne j}\Delta_i$. Each $\Delta^{(-j)}$ has the same distribution as the average of $M$ independent copies, and $(M+1)^{-1}\sum_{j=1}^{M+1}\Delta^{(-j)}
=(M+1)^{-1}\sum_{i=1}^{M+1}\Delta_i$. Therefore, convexity of the $L^1$ norm gives
\begin{align}
    \bar d_{\mathcal C_n}(M+1) &= \frac12 \mathbb E \left\| \frac{1}{M+1} \sum_{j=1}^{M+1}\Delta^{(-j)} \right\|_1 \\
    &\le \frac{1}{M+1} \sum_{j=1}^{M+1} \frac12\mathbb E\left\|\Delta^{(-j)}\right\|_1\\
    &=\bar d_{\mathcal C_n}(M).
\end{align}
So the expected detection distance is nonincreasing in the codebook size.
For any fixed \(0<\epsilon_1<\epsilon_2<1\), the second-order scaling implies \(M_n(\epsilon_1)<M_n(\epsilon_2)\) for all sufficiently large \(n\). Taking the blocklength limit gives
\begin{equation}
    F(1) \le F(\epsilon_2) \le F(\epsilon_1) \le F(0).
\end{equation}
Hence, \(F(\epsilon)\) is nonincreasing in \(\epsilon\).

Here, \(F(0)\) and \(F(1)\) are endpoint limits of the second-order function \(F(\epsilon)\), taken after the blocklength limit. For every fixed \(\epsilon\in(0,1)\),
\begin{equation}
    \frac{1}{n}\log M_n(\epsilon) \longrightarrow I(P_X,W).
\end{equation}
Thus, the two endpoints recover the corresponding fixed-rate detection
benchmarks, while remaining endpoints of the second-order regime. The monotonicity of \(F(\epsilon)\) does not in general imply that \(T(\epsilon)\) is monotone.

\subsection{Concentration and Deterministic Codebooks}

The preceding results concern an expectation over codebooks. To determine whether this expectation describes typical realizations, we bound the effect of replacing one codeword. This sensitivity bound yields concentration around the ensemble mean.

Define
\begin{equation}
    Z_n(\mathcal C_n) := d\left( P_{\mathcal C_n}W^n, P_{\mathcal C_n}\bar W_n^n \right).
\end{equation}
If the codebooks \(\mathcal C_n\) and \(\widetilde{\mathcal C}_n\) differ in only one codeword, then the triangle inequality for total variation distance yields
\begin{equation}
    \left| Z_n(\mathcal C_n) - Z_n(\widetilde{\mathcal C}_n) \right| \leq d\left( P_{\mathcal C_n}W^n, P_{\widetilde{\mathcal C}_n}W^n \right) + d\left( P_{\mathcal C_n}\bar W_n^n, P_{\widetilde{\mathcal C}_n}\bar W_n^n \right) \leq \frac{2}{M_n}.
\end{equation}
Since the codewords are mutually independent, McDiarmid's bounded-difference inequality \cite{mcdiarmid1989method} gives
\begin{equation}
    \Pr_{\mathcal C_n} \left\{ \left| Z_n(\mathcal C_n) - \mathbb E_{\mathcal C_n}Z_n(\mathcal C_n) \right| \geq t \right\} \leq 2\exp\left( -\frac{M_nt^2}{2} \right), \qquad t>0.
\end{equation}

Since \(M_n\to\infty\) and \(\mathbb E_{\mathcal C_n}Z_n(\mathcal C_n) \to F(\epsilon)\), it follows that
\begin{equation}
    Z_n(\mathcal C_n) \xrightarrow{\mathbb P} F(\epsilon).
\end{equation}
Thus, the second-order limit describes typical codebooks in the ensemble, not only their average.

In particular, taking \(t=M_n^{-1/4}\), the above concentration bound implies that, for every sufficiently large \(n\), there exists a deterministic codebook \(\mathcal C_n^\circ\) satisfying
\begin{equation}
    \left| Z_n(\mathcal C_n^\circ) - \mathbb E_{\mathcal C_n}Z_n(\mathcal C_n) \right| < M_n^{-1/4}.
\end{equation}
Since \(M_n^{-1/4}\to0\) and \(\mathbb E_{\mathcal C_n}Z_n(\mathcal C_n)
\to F(\epsilon)\), we obtain
\begin{equation}
    d\left( P_{\mathcal C_n^\circ}W^n, P_{\mathcal C_n^\circ}\bar W_n^n \right) \longrightarrow F(\epsilon).
\end{equation}
Therefore, there exists a sequence of deterministic codebooks of size \(M_n\) whose detection distances converge to \(F(\epsilon)\).

\section{Special Closed Forms of \texorpdfstring{\(F(\epsilon)\)}{F(epsilon)}}
\label{sec:structured-perturbations}

The general Gaussian expression retains both output-conditioned and residual fluctuations. We now examine when this dependence simplifies. The cases below distinguish vanishing covariance terms, preservation of the output marginal, a perturbation score determined entirely by the output, and a score proportional to information density. They explain how linear, constant, and plateau-then-decreasing profiles arise from the same limiting formula. Furthermore, the proofs of the following corollaries are provided in Appendix~\ref{app:revised-F}.

\begin{corollary}[Linear Closed Form]\label{cor:linear-closed-form}

Assume
\begin{align}
    \mathbb E[A(X,Y)L(X,Y)] &= 0, \\
    \mathbb E[a(Y)b(Y)] &= 0.
\end{align}
Then
\begin{equation}
    D(\epsilon) = (1-\epsilon) \left[ 2\Phi\left( \frac{\sqrt{J_{XY}}}{2} \right)-1 \right],
\end{equation}
and
\begin{equation}
    T(\epsilon) = \epsilon \left[ 2\Phi\left( \frac{\sqrt{J_Y}}{2} \right)-1 \right].
\end{equation}
Therefore,
\begin{equation}
    F(\epsilon) = (1-\epsilon) \left[ 2\Phi\left( \frac{\sqrt{J_{XY}}}{2} \right)-1 \right] + \epsilon \left[ 2\Phi\left( \frac{\sqrt{J_Y}}{2} \right)-1 \right].
\end{equation}
\end{corollary}

The two orthogonality conditions remove the relevant Gaussian dependence in the two contributions. Consequently, these conditions are sufficient for \(F(\epsilon)\) to be a linear interpolation between its endpoint values.

Furthermore, the linear case removes both the total covariance and the output covariance. If only their difference vanishes, the conditional shift disappears while dependence through the output may remain. This gives the weaker condition considered next.

\begin{corollary}[Residual Orthogonality]\label{cor:residual-orthogonality}

Assume
\begin{equation}
    \sigma_{AL}=0, 
\end{equation}
and define
\begin{align}
    C_Y&=\mathbb E[a(Y)b(Y)],\\
    k_Y&=\frac{C_Y}{\sqrt V},\\
    t_Y&=\frac{\sqrt{J_Y}}{2}.
\end{align}

If \(J_Y>0\), define
\begin{equation}
    \rho_Y=\frac{k_Y}{\sqrt{J_Y}}=
    \frac{C_Y}{\sqrt{VJ_Y}}.
\end{equation}
Then
\begin{equation}\label{eq:T-closed-form}
\begin{aligned}
    T(\epsilon) &=\Phi_2\left(z_\epsilon,t_Y;\rho_Y\right)-\Phi_2\left(z_\epsilon-k_Y,-t_Y;\rho_Y\right)\\
    &\quad+\frac12\left\{\Phi\left(z_\epsilon-k_Y\right)-\Phi(z_\epsilon)\right\}.
\end{aligned}
\end{equation}

If \(J_Y=0\), then
\begin{equation}\label{eq:J_Y=0}
    T(\epsilon)=0.
\end{equation}
Therefore, combining $D(\epsilon)$ in~\eqref{eq:D-closed-form} with $T(\epsilon)$ in~\eqref{eq:T-closed-form} when $J_Y>0$, or in~\eqref{eq:J_Y=0} when $J_Y=0$, gives the explicit form of $F(\epsilon)$.
\end{corollary}

Residual orthogonality requires the conditional covariance $\operatorname{Cov}(A, L \mid Y)$ to vanish only on average over $Y$, rather than for each output realization, and leaves the common covariance $C_Y = A_0$ unrestricted. Setting $\sigma_{AL} = 0$ removes the relative shift between the two conditional Gaussian probabilities in $T(\epsilon)$. Consequently, the low-density expression simplifies to the bivariate Gaussian form in~\eqref{eq:T-closed-form} without requiring $F(\epsilon)$ to be affine in $\epsilon$.

\begin{corollary}[Zero Output Perturbation]\label{cor:zero-output-perturbation}

Assume
\begin{equation}
    b(Y)=0\qquad\text{a.s.}
\end{equation}
Then
\begin{equation}\label{eqn:coro4-T}
    T(\epsilon)=\frac12\mathbb E\left|\Phi\left(\frac{\sqrt V z_\epsilon-U}{\sigma_A}\right)-\Phi\left(\frac{\sqrt V z_\epsilon-U-A_0}{\sigma_A}\right)\right|.
\end{equation}
The sign of the difference is fixed for all \(U\). Hence,
\begin{equation}\label{eq:T-output-zero-perturbation}
   T(\epsilon)=\frac12\left|\Phi(z_\epsilon)
    -\Phi(z_\epsilon-k_X)\right|.
\end{equation}
Combining \eqref{eq:D-closed-form} and
\eqref{eq:T-output-zero-perturbation}, we obtain
\begin{equation}
    F(\epsilon)=D(\epsilon)+\frac12\left|
    \Phi(z_\epsilon)-\Phi(z_\epsilon-k_X)\right|.
\end{equation}
\end{corollary}

The condition \(b(Y)=0\) preserves the output marginal exactly. Indeed, for every valid \(n\),
\begin{equation}
    \sum_xP_X(x)\bar W_n(y\mid x)=P_Y(y).
\end{equation}

Thus, the output-marginal detection cost is zero. Nevertheless, the low-density term selects codeword contributions according to the baseline information density, and the perturbation changes the conditional probability of satisfying this selection, producing the shift $A_0$ in~\eqref{eqn:coro4-T}. The weighted output measures can therefore differ even though the unweighted marginals coincide, allowing $T(\epsilon)$ to be positive. If $J_{XY} > 0$, the total limiting distance $F(\epsilon)$ remains positive for every $\epsilon \in (0, 1)$ and tends to zero only at the soft-covering endpoint $\epsilon \uparrow 1$. 

\begin{corollary}[Pure Output Perturbation]\label{cor:pure-output-perturbation}

Assume
\begin{equation}
    L(X,Y)=b(Y)\quad\text{a.s.},
\end{equation}
or equivalently,
\begin{equation}
    \operatorname{Var}(L\mid Y)=0\quad\text{a.s.}
\end{equation}
Under this condition, we have $J_{XY}=J_Y$ and $\sigma_{AL}=0$.
Moreover, $(G,B)$ is jointly Gaussian with
\begin{equation}
    (G,B)\sim \mathcal N\!\left( 
    \begin{bmatrix}
        0\\
        0
    \end{bmatrix},
    \begin{bmatrix}
        1 & \dfrac{\mathbb E[a(Y)b(Y)]}{\sqrt V}\\[1mm]
        \dfrac{\mathbb E[a(Y)b(Y)]}{\sqrt V} & J_Y
    \end{bmatrix}
    \right).
\end{equation}
We have
\begin{equation}
    T(\epsilon) = \frac12 \mathbb E \left[ \mathbf 1\{G<z_\epsilon\}  \left|1-e^{B-J_Y/2}\right| \right], 
\end{equation}
and
\begin{equation}
    D(\epsilon) = \frac12 \mathbb E \left[ \mathbf 1\{G\ge z_\epsilon\} \left|1-e^{B-J_Y/2}\right| \right].
\end{equation}
Hence,
\begin{equation}
    F(\epsilon)=T(\epsilon)+D(\epsilon)
    =\frac12\mathbb E\left[\left|1-e^{B-J_Y/2}\right|\right].
\end{equation}
Since
\(
B\sim\mathcal N(0,J_Y),
\)
we obtain
\begin{equation}
    F(\epsilon)=2\Phi\left(\frac{\sqrt{J_Y}}{2}\right)-1 .
\end{equation}
\end{corollary}

When $L(X,Y) = b(Y)$, the local likelihood ratio depends only on the output, changing the output marginal without altering the posterior input distribution given the output. The conditional and output-marginal detection costs therefore coincide, and varying $\epsilon$ redistributes the contributions between $T(\epsilon)$ and $D(\epsilon)$ while leaving their sum constant. Moreover, the finite-blocklength ensemble average equals the output-marginal detection distance for every codebook size $M_n$ (see Appendix~\ref{appidex:E-D}).

Alternatively, when the baseline channel has constant conditional mean information density across outputs, the fluctuation $U$ vanishes, reducing the low-density term to a scalar Gaussian likelihood-ratio expression. 

\begin{corollary}[Constant Conditional Mean
Information Density]\label{cor:output-information-regularity}

Assume
\begin{equation}
    \operatorname{Var}(a(Y))=0,
\end{equation}
and define
\begin{equation}
    q_\epsilon=\Phi(z_\epsilon-k_X).
\end{equation}
Then
\begin{equation}
    T(\epsilon)=\frac12\mathbb E
    \left|\epsilon-q_\epsilon e^{B-J_Y/2}
    \right|.
\end{equation}

If \(J_Y>0\), define
\begin{align}
    r_\epsilon &= \frac{\log(\epsilon/q_\epsilon)+J_Y/2}{\sqrt{J_Y}},\\
    s_\epsilon &= \frac{\log(\epsilon/q_\epsilon)-J_Y/2}{\sqrt{J_Y}}.
\end{align}
Then
\begin{equation}\label{eq:T-residual-orthogonality-closed-form}
    T(\epsilon)=\frac12\left[\epsilon\left\{2\Phi(r_\epsilon)-1\right\}+q_\epsilon\left\{1-2\Phi(s_\epsilon)\right\}\right].
\end{equation}

If \(J_Y=0\), then
\begin{equation}\label{eq:T-residual-orthogonality-J_Y=0}
    T(\epsilon)=\frac12\left|\epsilon-q_\epsilon\right|.
\end{equation}
Therefore, combining $D(\epsilon)$ in~\eqref{eq:D-closed-form} with $T(\epsilon)$ in~\eqref{eq:T-residual-orthogonality-closed-form} when $J_Y>0$, or in~\eqref{eq:T-residual-orthogonality-J_Y=0} when $J_Y=0$, gives the explicit form of $F(\epsilon)$.
\end{corollary}

The conditional mean information density is constant across outputs:
\begin{equation}
    \mathbb E[i(X;Y)\mid Y=y]=I.
\end{equation}
Hence, the output-measurable information-density fluctuation vanishes, reducing the low-density term to a scalar Gaussian likelihood-ratio expression.

\begin{corollary}[Matched Residual Perturbation]\label{cor:matched-residual-perturbation}

Assume that
\begin{align}
    \mathbb E[A\mid X] &= 0 \qquad \text{a.s.},\\
    \mathbb E[A\mid Y] &= 0 \qquad \text{a.s.},
\end{align}
and that, for a fixed \(\theta\in\mathbb R\), the perturbation score is proportional to the centered information density:
\begin{equation}
    L(X,Y)=\frac{\theta}{\sqrt V}A(X,Y)\qquad\text{a.s.}
\end{equation}
Then
\begin{equation}
    T(\epsilon)=\frac12\left|
    \Phi(z_\epsilon)-\Phi(z_\epsilon-\theta)\right|.
\end{equation}
The high-density term admits the closed form
\begin{equation}
    D(\epsilon)=
    \begin{cases}
        2\Phi\left(\dfrac{|\theta|}{2}\right)-1-\dfrac12\left|\Phi(z_\epsilon)-\Phi(z_\epsilon-\theta)\right|, & z_\epsilon<\dfrac{\theta}{2},\\[10pt]
        \dfrac12\left|\Phi(z_\epsilon)-\Phi(z_\epsilon-\theta)\right|, & z_\epsilon\ge\dfrac{\theta}{2}.
    \end{cases}
\end{equation}
Therefore,
\begin{equation}
    F(\epsilon)=
    \begin{cases}
        2\Phi\left(\dfrac{|\theta|}{2}\right)-1, & z_\epsilon<\dfrac{\theta}{2},\\[8pt]
        \left|\Phi(z_\epsilon)-\Phi(z_\epsilon-\theta)\right|, & z_\epsilon\ge\dfrac{\theta}{2}.
    \end{cases}
\end{equation}
\end{corollary}

The condition \(\mathbb E[A\mid X]=0\) ensures that
\begin{equation}
    W_\theta(y\mid x)=\frac{\theta}{\sqrt V}W(y\mid x)\bigl(i(x;y)-I\bigr),\qquad x\in\operatorname{supp}(P_X),
\end{equation}
has zero row sums. Setting the perturbation to zero for unused input symbols therefore gives a valid local channel perturbation direction. The condition \(\mathbb E[A\mid Y]=0\) preserves the output marginal. The perturbation score is a signed multiple of the centered information density, so these fluctuations are linearly dependent. For $\theta\neq 0$,  the limit remains at the codeword-wise detection cost for $z_\epsilon<\theta/2$ and decreases beyond this threshold. If $\theta=0$, the perturbation and all detection terms vanish.

\section{Numerical Illustrations}
\label{sec:numerical}

The numerical illustrations address three questions: how the Gaussian finite-blocklength expressions approach the limit, how the structured conditions shape the limiting profile, and how reversing a perturbation direction can change that profile while preserving both endpoints. 

\subsection{Gaussian Finite-Blocklength Bounds}

We first evaluate the Gaussian expressions in Theorem~\ref{thm:gaussian-n-letter-bounds} associated with the finite-blocklength bounds. The plotted curves retain the $O(\log n / \sqrt{n})$ transition remainders $R_n^\star$ and omit the $O(n^{-1/2})$ Gaussian replacement terms. They therefore represent Gaussian approximations to the upper and lower bounds, isolating the finite-blocklength behavior predicted by the three weighting constructions.

We consider the following binary-input binary-output channel and local perturbation:
\begin{equation}
    P_X=\begin{bmatrix}
        0.55 & 0.45
    \end{bmatrix},
    \qquad
    W=\begin{bmatrix}
        0.98 & 0.02\\
        0.20 & 0.80
    \end{bmatrix},
    \qquad
    W_{\theta}=\begin{bmatrix}
        0.50 & -0.50\\
        0.10 & -0.10
    \end{bmatrix}.    
\end{equation}

\begin{figure}[!htbp]
    \centering
    \includegraphics[width=0.98\columnwidth]
    {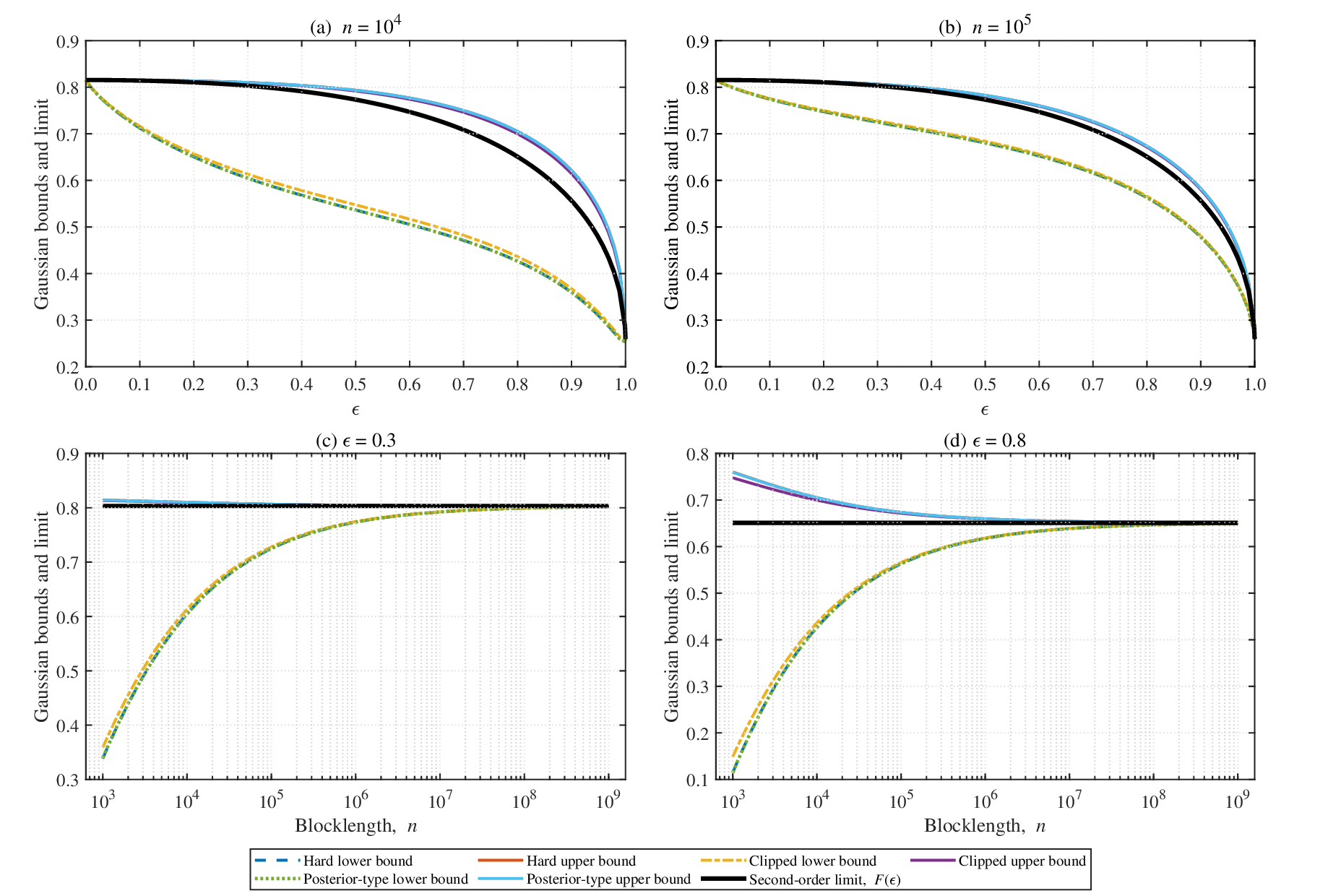}
    \caption{Gaussian approximations to the finite-blocklength detection-distance bounds for the specified binary-input binary-output channel. The Gaussian replacement remainders are omitted.
    Panels (a) and (b) vary $\epsilon$ at fixed blocklengths; panels (c) and (d) vary the blocklength at fixed $\epsilon$.}
    \label{fig:gaussian_bounds}
\end{figure}

Figure~\ref{fig:gaussian_bounds} compares the three Gaussian constructions with the limiting distance. Panels (a) and (b) vary $\epsilon$ at $n = 10^4$ and $n = 10^5$, respectively. The largest gaps occur in the intermediate-$\epsilon$ region, where the transition remainders contribute most visibly, and this separation narrows as the blocklength increases. Panels (c) and (d) fix $\epsilon = 0.3$ and $\epsilon = 0.8$, showing that all three constructions converge to their common asymptotic limit as $n$ grows. Together, these computations illustrate the vanishing of finite-blocklength corrections predicted by the analysis. 

\subsection{Unified Second-Order Limits}

We next present the decomposition of the unified second-order limit \(F(\epsilon)=T(\epsilon)+D(\epsilon)\) under general perturbations and perturbations satisfying specific conditions.

\begin{figure}[!htbp]
    \centering
    \includegraphics[width=1\columnwidth]
    {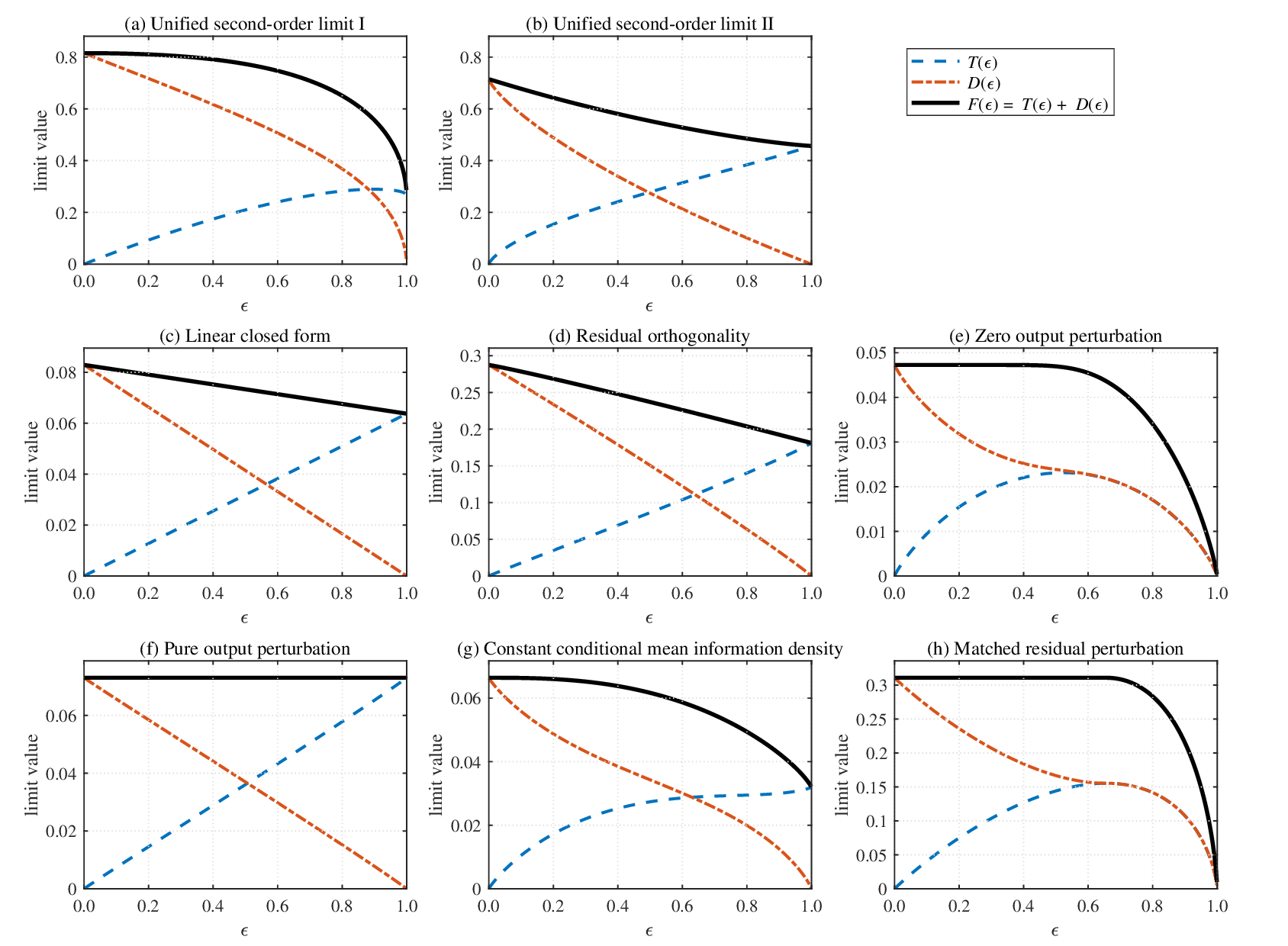}
    \caption{Decomposition of the unified second-order limit
    $F(\epsilon)=T(\epsilon)+D(\epsilon)$ under the general and
    structured channel perturbations specified in
    Table~\ref{tab:eight_case_parameters}.}
    \label{fig:second_order_limits}
\end{figure}

\begingroup

\newcommand{\EightPX}[2]{%
  \begingroup
  \renewcommand{\arraystretch}{0.95}%
  \begin{bmatrix}
    #1 & #2
  \end{bmatrix}%
  \endgroup
}

\newcommand{\EightMtwo}[4]{%
  \begingroup
  \renewcommand{\arraystretch}{0.95}%
  \begin{bmatrix}
    #1 & #2\\
    #3 & #4
  \end{bmatrix}%
  \endgroup
}

\newcommand{\EightMthree}[6]{%
  \begingroup
  \renewcommand{\arraystretch}{0.95}%
  \begin{bmatrix}
    #1 & #2 & #3\\
    #4 & #5 & #6
  \end{bmatrix}%
  \endgroup
}

\newcommand{\EightMatrixCell}[1]{%
  \raisebox{0pt}%
    [\dimexpr\height+2.5pt\relax]%
    [\dimexpr\depth+2.5pt\relax]%
    {#1}%
}

\begin{table}[!htbp]
\centering

\caption{Input, Channel, and Perturbation Parameters for the Eight Numerical Examples}
\label{tab:eight_case_parameters}

\footnotesize
\setlength{\tabcolsep}{5pt}
\renewcommand{\arraystretch}{1.0}

\resizebox{0.98\columnwidth}{!}{%
\begin{tabular}{|c|c|c|c|c|}
\hline

\textbf{Panel}
&
\textbf{Case}
&
\(\boldsymbol{P_X}\)
&
\(\boldsymbol{W}\)
&
\(\boldsymbol{W_{\theta}}\)
\\
\hline

(a)
&
General perturbation I
&
\(\EightPX{0.55}{0.45}\)
&
\EightMatrixCell{%
  \(\EightMtwo
    {0.98}{0.02}
    {0.20}{0.80}\)
}
&
\EightMatrixCell{%
  \(\EightMtwo
    {0.50}{-0.50}
    {0.10}{-0.10}\)
}
\\
\hline

(b)
&
General perturbation II
&
\(\EightPX{0.55}{0.45}\)
&
\EightMatrixCell{%
  \(\EightMtwo
    {0.98}{0.02}
    {0.20}{0.80}\)
}
&
\EightMatrixCell{%
  \(\EightMtwo
    {0.25}{-0.25}
    {1.00}{-1.00}\)
}
\\
\hline

(c)
&
Linear case
&
\(\EightPX{0.50}{0.50}\)
&
\EightMatrixCell{%
  \(\EightMtwo
    {0.82}{0.18}
    {0.18}{0.82}\)
}
&
\EightMatrixCell{%
  \(\EightMtwo
    {0.08}{-0.08}
    {0.08}{-0.08}\)
}
\\
\hline

(d)
&
Residual orthogonality
&
\(\EightPX{0.25}{0.75}\)
&
\EightMatrixCell{%
  \(\EightMtwo
    {0.90}{0.10}
    {0.10}{0.90}\)
}
&
\EightMatrixCell{%
  \(\EightMtwo
    {0.33}{-0.33}
    {0.17}{-0.17}\)
}
\\
\hline

(e)
&
Zero output perturbation
&
\(\EightPX{0.52}{0.48}\)
&
\EightMatrixCell{%
  \(\EightMtwo
    {0.90}{0.10}
    {0.25}{0.75}\)
}
&
\EightMatrixCell{%
  \(\EightMtwo
    {0.0400}{-0.0400}
    {-\dfrac{13}{300}}{\dfrac{13}{300}}\)
}
\\
\hline

(f)
&
Pure output perturbation
&
\(\EightPX{0.52}{0.48}\)
&
\EightMatrixCell{%
  \(\EightMthree
    {0.60}{0.30}{0.10}
    {0.20}{0.30}{0.50}\)
}
&
\EightMatrixCell{%
  \(\EightMthree
    {0.072}{-0.084}{0.012}
    {0.024}{-0.084}{0.060}\)
}
\\
\hline

(g)
&
Constant conditional mean 
information density
&
\(\EightPX{0.50}{0.50}\)
&
\EightMatrixCell{%
  \(\EightMtwo
    {0.82}{0.18}
    {0.18}{0.82}\)
}
&
\EightMatrixCell{%
  \(\EightMtwo
    {0.09}{-0.09}
    {-0.01}{0.01}\)
}
\\
\hline

(h)
&
Matched residual perturbation
&
\(\EightPX{0.50}{0.50}\)
&
\EightMatrixCell{%
  \(\EightMtwo
    {0.80}{0.20}
    {0.20}{0.80}\)
}
&
\EightMatrixCell{%
  \(\EightMtwo
    {0.32}{-0.32}
    {-0.32}{0.32}\)
}
\\
\hline
\end{tabular}%
}

\end{table}
\endgroup

Table~\ref{tab:eight_case_parameters} summarizes the input distribution $P_X$, channel matrix $W$, and perturbation direction $W_\theta$ for the eight examples, whose second-order limit decompositions are illustrated in Figure~\ref{fig:second_order_limits}.

These panels demonstrate how the perturbation structure shapes the second-order transition. Panels (a) and (b) exhibit distinct non-affine profiles under different perturbation directions despite sharing the same baseline channel and input distribution. Panels (c) and (d) contrast the linear interpolation obtained under both orthogonality conditions with the nonlinear behavior permitted by residual orthogonality alone. 

In panel (e), the output marginal remains unchanged so that $F(1) = 0$, yet the detection distance remains positive at interior rate offsets. In contrast, panel (f) shows that $T(\epsilon)$ and $D(\epsilon)$ can vary while their sum remains constant under identical endpoint costs. Panel~(g) illustrates that a constant conditional mean information density simplifies the low-information-density contribution without enforcing a linear total profile. Finally, panel (h) exhibits a plateau followed by a decrease, remaining constant for $z_\epsilon < \theta/2$ with the transition occurring at $\epsilon = \Phi(0.4) \approx 0.6554$ for $\theta = 0.8$.

Together, these examples show how the relationship between information-density fluctuations and the local perturbation score governs the transition, confirming that the limit is generally not a linear interpolation of its endpoint detection costs.

\subsection{Identical Endpoints with Different Intermediate Limits}

To illustrate the direction-reversal identity in Corollary~\ref{Coro:direction}, we compare the matched residual perturbation $W_\theta$ in Table~\ref{tab:eight_case_parameters}\ (h) with its opposite, retaining the same input distribution and baseline channel. The profiles $F_+$ and $F_-$ correspond to $\theta=+0.8$ and $\theta=-0.8$, respectively, in Corollary~\ref{cor:matched-residual-perturbation}. Both directions satisfy $J_{XY}=0.64$ and $J_Y=0$, yielding identical endpoint values:
\begin{align}
    F_+(0)&=F_-(0)=2\Phi(0.4)-1\approx0.3108,\\
    F_+(1)&=F_-(1)=0.
\end{align}

For the direction $W_\theta$ in Table~\ref{tab:eight_case_parameters}\ (h), the matched-score relation gives $k_X=0.8$. Corollary~\ref{Coro:direction} therefore yields
\begin{equation}
    F_-(\Phi(z))=F_+(\Phi(z+0.8)),\qquad z\in\mathbb R. \label{eq:direction-reversal-numerical-example}
\end{equation}
In particular, at $\epsilon=1/2$, the limiting values differ:
\begin{equation}
    F_+(1/2)\approx0.3108,\qquad F_-(1/2)\approx0.2881.
\end{equation}

\begin{figure}[!htbp]
    \centering
    \includegraphics[width=0.925\columnwidth]
    {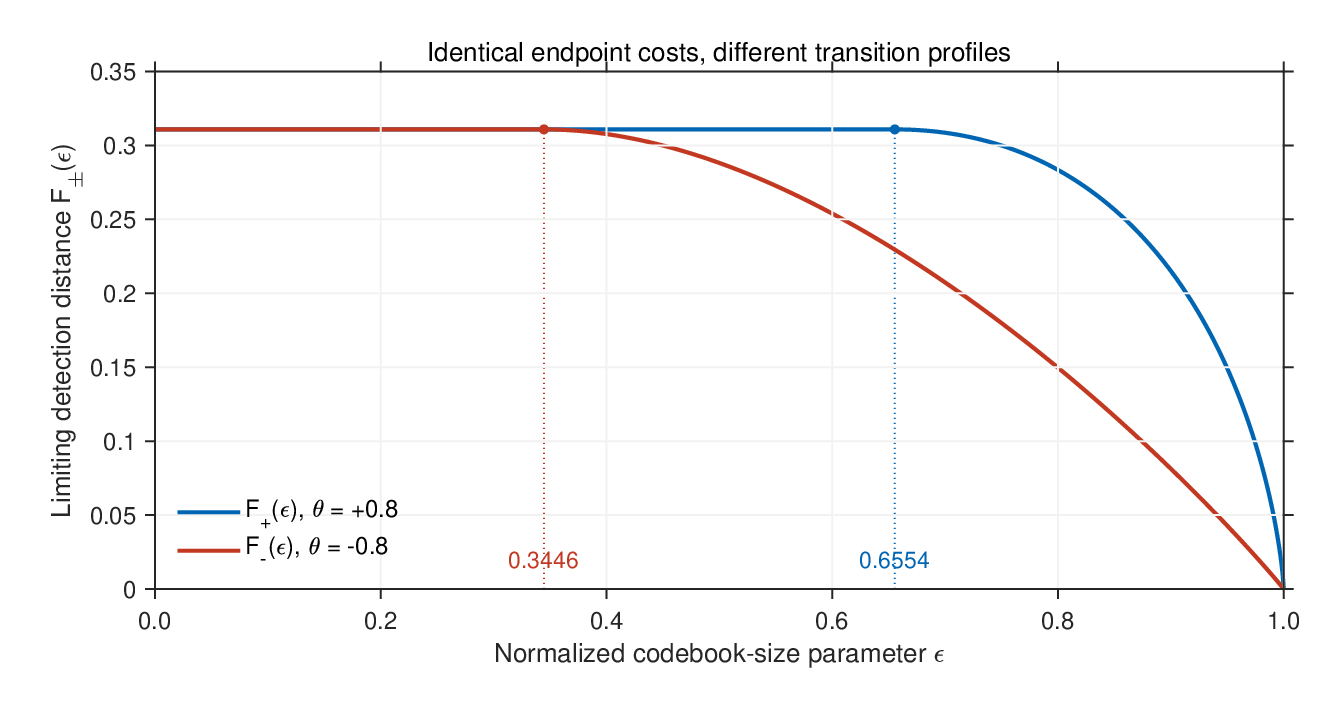}
    \caption{Second-order limiting detection distances for opposite matched residual perturbations with identical endpoint costs. The blue and red solid curves show $F_+(\epsilon)$ for $\theta=+0.8$ and $F_-(\epsilon)$ for $\theta=-0.8$, respectively.
    }
    \label{fig:opposite_matched_limits}
\end{figure}

Figure~\ref{fig:opposite_matched_limits} compares the two limiting profiles. The plateau thresholds  occur at $z=0.4$ and $z=-0.4$, corresponding to $\epsilon=\Phi(0.4)\approx0.6554$ and $\epsilon=\Phi(-0.4)\approx0.3446$, respectively. Thus, direction reversal shifts the profile to the left by $0.8$ in $z$,  rather than by a constant amount in $\epsilon$. The endpoint costs depend only on $J_{XY}$ and $J_Y$, whereas the  displacement depends on $k_X$, showing why the endpoints alone do not determine the transition.




\section{Conclusion}
\label{sec:conclusion}

We have characterized the expected total variation distance between the output mixtures of a full-support finite-alphabet discrete memoryless channel and its $n^{-1/2}$-order local perturbation when both are generated by the same iid codebook. Under the prescribed bounded-offset second-order scaling around $I(P_X,W)$, the distance converges to an explicit Gaussian limit $F(\epsilon)=T(\epsilon)+D(\epsilon)$ with error $O(\log n/\sqrt{n})$. The limit separates the discrepancy remaining after averaging low-information-density codeword contributions from the codeword-wise discrepancy in the high-information-density region. It is nonincreasing in $\epsilon$, with endpoint limits equal to the codeword-wise and output-marginal detection costs.

The endpoint costs do not generally determine the interior transition, which also depends on the joint fluctuations of information density and the perturbation score, including their output-conditioned components. Structured perturbations yield linear, constant, and plateau-then-decreasing profiles. Reversing the perturbation direction translates the limiting profile in the normalized rate coordinate $\Phi^{-1}(\epsilon)$, with displacement determined by the directional derivative of mutual information. Weighted one-shot bounds give finite-blocklength Gaussian approximations, while concentration shows that the same limit describes typical codebooks and is attained by a sequence of deterministic codebooks. For embedding schemes whose induced alternative output law approaches the reference mixture in expected total variation, the characterization also gives the limiting expected detection distance.

\section*{Acknowledgments}
The authors acknowledge Prof. Lin Zhou (Southern University of Science and Technology) for providing helpful comments and suggestions.

\appendices

\section{Proof of Theorem~\ref{thm:general-one-shot-bound}}\label{app:revised-A}

\subsection{Upper Bound}

Using $W=W_\alpha+W_{1-\alpha}$ and the analogous identity for $\bar W_n$, add and subtract the two mean $\alpha$-weighted outputs to obtain
\begin{align}
    P_{\mathcal C}W-P_{\mathcal C}\bar W_n &=(P_{\mathcal C}W_\alpha-P_XW_\alpha)+(P_XW_\alpha-P_X\bar W_{n,\alpha})\nonumber\\
    &\quad+(P_X\bar W_{n,\alpha} -P_{\mathcal C}\bar W_{n,\alpha})+(P_{\mathcal C}W_{1-\alpha} -P_{\mathcal C}\bar W_{n,1-\alpha}).
    \label{eq:revised-upper-decomposition}
\end{align}

Fix $y$. For the channel $W$, $P_{\mathcal C}W_\alpha(y)$ averages $M$ independent copies of $\alpha(X,y)W(y\mid X)$, with mean $P_XW_\alpha(y)$. Cauchy--Schwarz, independence, and $\operatorname{Var}(Z)\le\mathbb EZ^2$ give
\begin{align}
    \mathbb E_{\mathcal C} |P_{\mathcal C}W_\alpha(y)-P_XW_\alpha(y)| &\le \sqrt{\operatorname{Var}_{\mathcal C} (P_{\mathcal C}W_\alpha(y))}\\ &=\sqrt{\frac1M \operatorname{Var}_X(\alpha(X,y)W(y\mid X))}\\
    &\le\sqrt{\frac1M \mathbb E_X[\alpha(X,y)^2W(y\mid X)^2]}.
    \label{eq:revised-coordinate-variance}
\end{align}

Summing over $y$ and applying Cauchy--Schwarz with reference measure $P_Y$ gives
\begin{equation}
    \mathbb E_{\mathcal C} d(P_{\mathcal C}W_\alpha,P_XW_\alpha) \le\frac12\sqrt{\frac1M\sum_y \frac{\mathbb E_X[\alpha(X,y)^2W(y\mid X)^2]}{P_Y(y)}} =\eta_W(\alpha).
    \label{eq:revised-channel-approximation}
\end{equation}

Repeating this calculation with $W$ replaced by $\bar W_n$, while keeping $P_Y$ as the reference measure and using $\bar W_n(y|x)^2=W(y|x)^2\Lambda_n(x,y)^2$ to express the second-moment term as an expectation under $P_{XY}$, gives
\begin{equation}
    \mathbb E_{\mathcal C}d(P_{\mathcal C}\bar W_{n,\alpha},P_X\bar W_{n,\alpha})\le\eta_{\bar W_n}(\alpha).
    \label{eq:revised-alternative-approximation}
\end{equation}

The second term in \eqref{eq:revised-upper-decomposition} has total variation norm
\begin{equation}
    T(\alpha)=d(P_XW_\alpha,P_X\bar W_{n,\alpha}).\label{eq:revised-upper-T-definition}
\end{equation}
For the fourth term, the triangle inequality and $\mathbb E_{\mathcal C}P_{\mathcal C}(x)=P_X(x)$ give
\begin{align}
    \mathbb E_{\mathcal C} d(P_{\mathcal C}W_{1-\alpha}, P_{\mathcal C}\bar W_{n,1-\alpha}) &\le\frac12\mathbb E_X\!\left[ \sum_y(1-\alpha(X,y)) |W(y\mid X)-\bar W_n(y\mid X)| \right]\\
    &=\frac12\mathbb E_{P_{XY}}\!\left[ (1-\alpha(X,Y))|1-\Lambda_n(X,Y)| \right] =D(1-\alpha).\label{eq:revised-upper-complement-part}
\end{align}

Taking the expected total variation norm in
\eqref{eq:revised-upper-decomposition} and applying the preceding bounds gives
\begin{equation}
    \bar d_{\mathcal C} \le T(\alpha)+D(1-\alpha) +\eta_W(\alpha)+\eta_{\bar W_n} (\alpha).\label{eq:revised-one-shot-upper}
\end{equation}

\subsection{Lower Bound}

Let $\Delta_{\mathcal C}^w=P_{\mathcal C}W_w-P_{\mathcal C}\bar W_{n,w}$ for $w\in\{\alpha,\beta,\mu\}$, and use $\|\nu\|_{\rm TV}=\frac12\sum_y|\nu(y)|$ for a signed measure. Since $\alpha+\beta+\mu=1$, the scalar inequality $|u+v+w|\ge |u|+|v|-|w|-2\min\{|u|,|v|\}$ gives
\begin{equation}
    \bar d_{\mathcal C}\ge\mathbb E\|\Delta_{\mathcal C}^\alpha\|_{\rm TV}+\mathbb E\|\Delta_{\mathcal C}^\beta\|_{\rm TV}-\mathbb E\|\Delta_{\mathcal C}^\mu\|_{\rm TV}-\mathbb E\Omega_{\mathcal C},
    \label{eq:revised-lower-decomposition}
\end{equation}
\begin{equation}
    \Omega_{\mathcal C}=\sum_y\min\{|\Delta_{\mathcal C}^\alpha(y)|,|\Delta_{\mathcal C}^\beta(y)|\}.\label{eq:revised-cross-cancellation}
\end{equation}

Convexity gives
\begin{equation}
    \mathbb E\|\Delta_{\mathcal C}^\alpha\|_{\rm TV}\ge\|\mathbb E\Delta_{\mathcal C}^\alpha\|_{\rm TV}=T(\alpha).\label{eq:revised-convex-low}
\end{equation}

The triangle inequality applied to the sum over codewords gives
\begin{equation}
    \mathbb E\|\Delta_{\mathcal C}^\mu\|_{\rm TV}\le\frac12\mathbb E_X\!\left[\sum_y\mu(X,y)|W(y\mid X)-\bar W_n(y\mid X)|\right]=R(\mu).
    \label{eq:revised-triangle-residual}
\end{equation}

For fixed $y$, put $\mathcal H(y)=\{x:(x,y)\in\mathcal H\}$ and $p_{\mathcal H}(y)=P_X(\mathcal H(y))$. The information-density threshold implies
\begin{equation}
    p_{\mathcal H}(y)\le\sum_xP_X(x)\frac{W(y\mid x)}{Me^\tau P_Y(y)}=\frac{e^{-\tau}}M.
    \label{eq:revised-high-sparsity}
\end{equation}

For each $m$, retain the event $\mathcal E_{m,y}$ on which $X(m)\in\mathcal H(y)$ and every other codeword lies outside $\mathcal H(y)$. For fixed $y$ these events are disjoint. Since $\beta$ vanishes outside $\mathcal H$, on $\mathcal E_{m,y}$ only the $m$th summand contributes. Thus, pointwise,
\begin{equation}
    |\Delta_{\mathcal C}^\beta(y)|\ge\frac1M\sum_{m=1}^M\beta(X(m),y)|W(y\mid X(m))-\bar W_n(y\mid X(m))|\mathbf1_{\mathcal E_{m,y}}.
    \label{eq:revised-single-codeword-event}
\end{equation}

Independence supplies the factor $(1-p_{\mathcal H}(y))^{M-1}$, and summing over $m$ cancels $1/M$. Consequently,
\begin{align}
    \mathbb E\|\Delta_{\mathcal C}^\beta\|_{\rm TV} &\ge\frac12\sum_{x,y}P_X(x)\beta(x,y)|W(y\mid x)-\bar W_n(y\mid x)|(1-p_{\mathcal H}(y))^{M-1}\\
    &\ge (1-e^{-\tau})D(\beta)\ge D(\beta)-e^{-\tau}.\label{eq:revised-high-collision-loss}
\end{align}
Here $1-(1-p_{\mathcal H}(y))^{M-1}\le(M-1)p_{\mathcal H}(y)\le e^{-\tau}$ and $D(\beta)\le1$. The latter follows from
$D(\beta)\le\frac12\sum_{x,y}P_X(x)
|W(y|x)-\bar W_n(y|x)|\le1$.

For cross-cancellation, let $\mathcal S_{\mathcal C}=\{y:\exists m,\ X(m)\in\mathcal H(y)\}$. The $\beta$-part is zero outside this set; hence
\begin{equation}
    \Omega_{\mathcal C}\le P_{\mathcal C}W_\alpha(\mathcal S_{\mathcal C})+P_{\mathcal C}\bar W_{n,\alpha}(\mathcal S_{\mathcal C}).
    \label{eq:revised-cross-support}
\end{equation}

By symmetry, it suffices to consider the first codeword. For fixed $y$, the event $y\in\mathcal S_{\mathcal C}$ is the union of the events $X(1)\in\mathcal H(y)$ and
$X(m)\in\mathcal H(y)$ for at least one $m\ne1$. The latter event is independent of $X(1)$ and has probability at most $(M-1)p_{\mathcal H}(y)$. Thus
\begin{align}
    \mathbb E P_{\mathcal C}W_\alpha(\mathcal S_{\mathcal C}) &\le\sum_y\mathbb E_X[\alpha(X,y)W(y\mid X)\mathbf1_{\mathcal H}(X,y)]\nonumber\\
    &\quad+\sum_y\mathbb E_X[\alpha(X,y)W(y\mid X)](M-1)p_{\mathcal H}(y)\\
    &\le\delta_{\mathcal H}+e^{-\tau}.
    \label{eq:revised-cross-mass}
\end{align}

The same estimate holds for $\bar W_n$, since each of its rows also sums to one. If $\mathcal H$ is empty, take $\delta_{\mathcal H}=0$. Therefore $\mathbb E\Omega_{\mathcal C}\le2\delta_{\mathcal H}+2e^{-\tau}$. Substituting \eqref{eq:revised-convex-low}, \eqref{eq:revised-triangle-residual}, and \eqref{eq:revised-high-collision-loss} into \eqref{eq:revised-lower-decomposition} proves
\begin{equation}
    \bar d_{\mathcal C}\ge T(\alpha)+D(\beta)-R(\mu)-3e^{-\tau}-2\delta_{\mathcal H}.
    \label{eq:revised-one-shot-lower}
\end{equation}

Since $D(1-\alpha)=D(\beta)+R(\mu)$, the alternative lower bound contains $D(1-\alpha)-2R(\mu)$. Together with \eqref{eq:revised-one-shot-upper}, this proves Theorem~\ref{thm:general-one-shot-bound}.

\section{Proof of Corollary~\ref{cor:lower}}\label{app:revised-B}
Put $t=i(x;y)-\log M+\tau$. The weights are
$\alpha^{\rm hard}=\mathbf1\{t\le0\}$,
$\alpha^{\rm clip}=e^{-\max(t,0)/2}$, and
$\alpha^{\rm post}=(1+e^t)^{-1}$. Since $e^{i-\log M}=e^{t-\tau}$,
\begin{align}
    (\alpha^{\rm hard})^2e^{i-\log M} &=e^{-\tau}e^t\mathbf1\{t\le0\}\le e^{-\tau},
    \label{eq:revised-weight-square-hard}\\
    (\alpha^{\rm clip})^2e^{i-\log M} &=e^{-\tau}e^{t-\max(t,0)}\le e^{-\tau},\\
    (\alpha^{\rm post})^2e^{i-\log M} &=e^{-\tau}\frac{e^t}{(1+e^t)^2}\le\frac{e^{-\tau}}4.\label{eq:revised-weight-square}
\end{align}

The last estimate uses $(1+e^t)^2\ge4e^t$.
On $\mathcal H$, $t\ge2\tau>0$, so the corresponding bounds on $\delta_{\mathcal H}$ are $0$, $e^{-\tau}$, and $e^{-2\tau}$.
From the definitions of the variance penalties and the identity
$W(Y|X)/P_Y(Y)=e^{i(X;Y)}$, we obtain
\begin{align}
    4\eta_W(\alpha)^2 &=\mathbb E_{P_{XY}}[\alpha^2e^{i-\log M}],
    \label{eq:revised-variance-penalty-square-W}\\
    4\eta_{\bar W_n}(\alpha)^2 &=\mathbb E_{P_{XY}}[\alpha^2e^{i-\log M}\Lambda_n^2].\label{eq:revised-variance-penalty-square}
\end{align}

Substituting
\eqref{eq:revised-weight-square-hard}--\eqref{eq:revised-weight-square}
into
\eqref{eq:revised-variance-penalty-square-W}--\eqref{eq:revised-variance-penalty-square} and using $\mathbb E_{P_{XY}}\Lambda_n^2=\gamma^2$ yields,
after taking square roots and adding,
\begin{align}
    \eta_W(\alpha)+\eta_{\bar W_n}(\alpha) &\le\frac{1+\gamma}{2}e^{-\tau/2},\qquad\alpha\in\{\alpha^{\rm hard},\alpha^{\rm clip}\},
    \label{eq:revised-variance-penalties-hard-clip}\\
    \eta_W(\alpha)+\eta_{\bar W_n}(\alpha) &\le\frac{1+\gamma}{4}e^{-\tau/2},\qquad\alpha=\alpha^{\rm post}.
    \label{eq:revised-variance-penalties}
\end{align}

For the hard weight, $\beta=\mathbf1_{\mathcal H}$ and
$\mu=\mathbf1_{\mathcal B}$, so the lower penalty is $3e^{-\tau}$. For the clipped and posterior-type weights, substitute $D(\beta)=D(1-\alpha)-R(\mu)$ into \eqref{eq:revised-one-shot-lower};
the resulting lower penalties are $5e^{-\tau}$ and $3e^{-\tau}+2e^{-2\tau}$, respectively. Together with \eqref{eq:revised-one-shot-upper} and
\eqref{eq:revised-variance-penalties-hard-clip}--\eqref{eq:revised-variance-penalties}, this proves all three bounds.

\section{Proofs of Lemma~\ref{lem:gaussian-limits} and Theorem~\ref{thm:gaussian-n-letter-bounds}}\label{app:revised-C}

We use three auxiliary lemmas on likelihood-ratio approximation, Gaussian approximation over convex sets, and conditional normal
approximation to prove Lemma~\ref{lem:gaussian-limits} and establish $O(n^{-1/2})$ replacement bounds for all three weights in Theorem~\ref{thm:gaussian-n-letter-bounds}, allowing singular joint covariance matrices. The positive constant $C$ may change between displays. In the applications below, replacement constants depend only on the fixed channel and
perturbation statistics and are independent of $n$ and the thresholds; constants in the final bounds may also depend on a fixed bound for the $O(1)$ term in the codebook-size scaling.

\subsection{Nondegeneracy and Likelihood-Ratio Approximation}\label{app:revised-C-likelihood}

Define the block likelihood ratio and its output-conditioned counterpart by
\begin{align}
    \ell_n&:=\frac{\bar W_n^n(Y^n\mid X^n)}{W^n(Y^n\mid X^n)}=\prod_{i=1}^n\Lambda_n(X_i,Y_i).\label{eq:revised-block-likelihood-joint}\\
    \ell_{Y,n}&:=\mathbb E[\ell_n\mid Y^n]=\prod_{i=1}^n\left(1+\frac{b(Y_i)}{\sqrt n}\right).\label{eq:revised-block-likelihood}
\end{align}

The product identity follows from conditional independence of the $X_i$ given $Y^n$ and $\mathbb E[L\mid Y]=b(Y)$. Also, the zero row sums of $W_\theta$ imply $\mathbb E[L\mid X]=0$, and hence $\mathbb EL=\mathbb Eb(Y)=0$.

\begin{lemma}\label{lem:revised-likelihood}
Under the main-text assumptions, $\sigma_A>0$ and $I>0$. Moreover,
\begin{equation}
    \mathbb E|\ell_n-e^{S_n-J_{XY}/2}|+\mathbb E|\ell_{Y,n}-e^{B_n-J_Y/2}|\le Cn^{-1/2},\label{eq:revised-likelihood-L1}
\end{equation}
\begin{equation}
    \mathbb E\ell_n^2=(1+J_{XY}/n)^n\le e^{J_{XY}}.\label{eq:revised-likelihood-second-moment}
\end{equation}

For every fixed $t\in\mathbb R$, $\mathbb Ee^{tS_n}$ and $\mathbb Ee^{tB_n}$ are uniformly bounded.
\end{lemma}

\begin{IEEEproof}
If $\sigma_A=0$, information density is a function of $Y$ alone. Full support then makes $W(y\mid x)/P_Y(y)$ independent of $x\in\operatorname{supp}(P_X)$ for every $y$. Averaging this ratio over $P_X$ forces it to equal one, contradicting $V>0$. Likewise, $I=0$ forces $W(\cdot\mid x)=P_Y$ on that support and hence $V=0$.

For the approximation, let $Z_i$ be i.i.d. copies of a bounded centered score $Z$ with variance $J$. For sufficiently large $n$, Taylor expansion, with a uniform cubic remainder, gives
\begin{align}
    \log\prod_{i=1}^n(1+Z_i/\sqrt n) &=n^{-1/2}\sum_{i=1}^nZ_i-J/2+E_n,
    \label{eq:revised-log-likelihood-expansion}\\
    E_n &=-\frac12\left(\frac1n\sum_{i=1}^nZ_i^2-J\right)+O(n^{-1/2}).
\end{align}

The remainder $E_n$ is uniformly bounded. Independence gives $\mathbb EE_n^2\le C/n$, and for every fixed $t$,
\begin{equation}
    \mathbb E\exp\left(tn^{-1/2}\sum_{i=1}^nZ_i\right)=\{\mathbb Ee^{tZ/\sqrt n}\}^n=\exp\{t^2J/2+O(n^{-1/2})\}.\label{eq:revised-score-exponential-moment}
\end{equation}

Writing the product in \eqref{eq:revised-log-likelihood-expansion} as an exponential, use $|e^{E_n}-1|\le C|E_n|$ and Cauchy--Schwarz to obtain
\begin{align}
    \mathbb E\left|\prod_{i=1}^n(1+Z_i/\sqrt n)-e^{n^{-1/2}\sum_iZ_i-J/2}\right| &\le C\left(\mathbb Ee^{2n^{-1/2}\sum_iZ_i-J}\right)^{1/2}(\mathbb EE_n^2)^{1/2}\\
    &\le Cn^{-1/2}.\label{eq:revised-exponential-L1-step}
\end{align}

Apply this calculation to $Z=L$ and $Z=b(Y)$ using
\eqref{eq:revised-block-likelihood-joint}--\eqref{eq:revised-block-likelihood}. Finally, $\mathbb E(1+L/\sqrt n)^2=1+J_{XY}/n$ proves
\eqref{eq:revised-likelihood-second-moment} exactly.
\end{IEEEproof}

\subsection{Convex-Set Replacement Under Exponential Tilting}\label{app:revised-C-convex}

\begin{lemma}\label{lem:revised-convex-tilt}
Let $Z$ be a centered finite-support vector with covariance $\Sigma$, let $Z_n=n^{-1/2}\sum_{i=1}^nZ_i$ for independent copies $Z_i$, and let $Z_\infty\sim\mathcal N(0,\Sigma)$. For fixed $v\in\mathbb R^d$,
\begin{equation}
    \sup_{K\ \mathrm{convex}}|\Pr\{Z_n\in K\}-\Pr\{Z_\infty\in K\}|\le Cn^{-1/2},
    \label{eq:revised-convex-ordinary}
\end{equation}
\begin{equation}
    \sup_{K\ \mathrm{convex}}\Big|\mathbb E[e^{v^\top Z_n-v^\top\Sigma v/2}\mathbf1_K(Z_n)]-\mathbb E[e^{v^\top Z_\infty-v^\top\Sigma v/2}\mathbf1_K(Z_\infty)]\Big|\le Cn^{-1/2}.\label{eq:revised-convex-tilted}
\end{equation}

\end{lemma}

\begin{IEEEproof}
Work on $E=\operatorname{range}(\Sigma)$. If $q\in\ker(\Sigma)$, then $\mathbb E(q^\top Z)^2=0$, so $Z\in E$ almost surely. Its covariance on $E$ is positive definite unless $E=\{0\}$, in which case both claims are exact. Whitening on this fixed subspace and applying the convex-set Berry--Esseen bound \cite[Thm.~1.1]{Raic2019} proves \eqref{eq:revised-convex-ordinary}.

Define $m_n=\mathbb E e^{v^\top Z/\sqrt n}$ and tilt the single-letter law by density $e^{v^\top Z/\sqrt n}/m_n$. Write $\mathbb E_n^\dagger$ and $\operatorname{Cov}_n^\dagger$
for expectation and covariance under this tilted law. For functions of $Z_n$, $\mathbb E_n^\dagger$ denotes expectation when the summands are independent with this
tilted law. Taylor expansion gives
\begin{align}
    m_n &=1+\frac{v^\top\Sigma v}{2n}+O(n^{-3/2}),\\
    \mathbb E_n^\dagger Z &=\frac{\Sigma v}{\sqrt n}+O(n^{-1}),\\
    \operatorname{Cov}_n^\dagger(Z) &=\Sigma+O(n^{-1/2}).\label{eq:revised-tilt-single-expansion}
\end{align}

The tilt leaves the support unchanged. On $E$, its covariance remains uniformly positive definite and its centered third absolute moment is uniformly bounded. Berry--Esseen therefore gives a uniform $Cn^{-1/2}$ approximation under the tilted product law by $\mathcal N(\mu_n^\dagger,\Sigma_n^\dagger)$, where $\mu_n^\dagger=\sqrt n\mathbb E_n^\dagger Z$ and $\Sigma_n^\dagger=\operatorname{Cov}_n^\dagger(Z)$. All vectors and matrices in the next comparison are restricted to $E$, with $r=\dim E$:
\begin{align}
    D_{\rm KL}\big(\mathcal N(\mu_n^\dagger,\Sigma_n^\dagger)\|\mathcal N(\Sigma v,\Sigma)\big)=\frac12\big[&\operatorname{tr}(\Sigma^{-1}\Sigma_n^\dagger)-r-\log\det(\Sigma^{-1}\Sigma_n^\dagger)\nonumber\\
    &+(\mu_n^\dagger-\Sigma v)^\top\Sigma^{-1}(\mu_n^\dagger-\Sigma v)\big]=O(n^{-1}).\label{eq:revised-gaussian-KL}
\end{align}

The trace and log-determinant have canceling first-order terms, and the mean difference is $O(n^{-1/2})$. Pinsker's inequality thus gives total variation $O(n^{-1/2})$ between these two Gaussian laws. For a convex $K$, the change of measure is
\begin{equation}
    \mathbb E[e^{v^\top Z_n-v^\top\Sigma v/2}\mathbf1_K(Z_n)]
    =e^{-v^\top\Sigma v/2}m_n^n
    \mathbb E_n^\dagger[\mathbf1_K(Z_n)],
    \qquad e^{-v^\top\Sigma v/2}m_n^n=1+O(n^{-1/2}).
    \label{eq:revised-tilt-change-measure}
\end{equation}

The Gaussian tilting identity
\begin{equation}
    \mathbb E[e^{v^\top Z_\infty-v^\top\Sigma v/2}f(Z_\infty)] =\mathbb Ef(Z_\infty+\Sigma v)\label{eq:revised-gaussian-tilt}
\end{equation}
now proves \eqref{eq:revised-convex-tilted}. The identity holds for nonnegative measurable $f$, and for signed $f$ when the expectations are finite. All comparisons take place on the same $E$.
\end{IEEEproof}

For a measurable function $f:\mathbb R^d\to[0,1]$, the layer-cake identity gives
\begin{equation*}
    f(z)=\int_0^1\mathbf1_{K_t}(z)\,dt,
    \qquad K_t:=\{z:f(z)\ge t\}.
\end{equation*}
For $w(z)=1$ or $w(z)=e^{v^\top z-v^\top\Sigma v/2}$, Tonelli's theorem yields
\begin{equation*}
    \mathbb E[w(Z_n)f(Z_n)]
    =\int_0^1\mathbb E[w(Z_n)\mathbf1_{K_t}(Z_n)]\,dt,
\end{equation*}
and the same identity holds with $Z_n$ replaced by $Z_\infty$.
If every $K_t$ is convex, apply \eqref{eq:revised-convex-ordinary} or \eqref{eq:revised-convex-tilted} to each integrand and integrate the uniform error bound over $t\in(0,1)$.
Thus both bounds extend uniformly to $[0,1]$-valued functions whose superlevel sets are convex. The level sets needed for the weighted terms are verified
in Appendix~\ref{app:revised-C-replacement}.

\subsection{Conditional Normal Approximation}\label{app:revised-C-conditional}

Let $\mathsf P_0=P_{X^n\mid Y^n}$ and let $\mathsf P_1$ be its exact conditional tilt, with $d\mathsf P_1/d\mathsf P_0=\ell_n/\ell_{Y,n}$. Both are conditional product laws.
Write $\mathbb E_j[\cdot\mid Y^n]$ and $\operatorname{Var}_j(\cdot\mid Y^n)$ for conditional expectation and variance under $\mathsf P_j$, with the same subscript convention for single-letter conditional moments, $j=0,1$. Unsubscripted single-letter conditional moments are under $P_{XY}$, and all outer expectations over $Y^n$ are under $P_Y^n$. In particular,
\begin{equation}
    \mathsf P_1(x^n\mid y^n)=\prod_{i=1}^n P_{X\mid Y}(x_i\mid y_i) \frac{1+L(x_i,y_i)/\sqrt n}{1+b(y_i)/\sqrt n}.\label{eq:revised-conditional-product-tilt}
\end{equation}

Write $A_i:=A(X_i,Y_i)$. For $j=0,1$, define
\begin{equation}
    K_{j,n}(Y^n)=\sup_{t\in\mathbb R} \left|\mathsf P_j\left\{n^{-1/2}\sum_{i=1}^n A_i\le t\mid Y^n\right\} -\Phi\left(\frac{t-U_n-j\sigma_{AL}}{\sigma_A}\right)\right|.
    \label{eq:revised-conditional-K}
\end{equation}

\begin{lemma}\label{lem:revised-conditional-normal}
For $j=0,1$, with outer expectation under $P_Y^n$,
\begin{equation}
    \mathbb EK_{j,n}(Y^n)^2\le C/n.\label{eq:revised-conditional-K-L2}
\end{equation}

If $f_n:\mathbb R\to[0,1]$ is nonincreasing and left-continuous, put $p_{j,n}(u)=\mathbb E_Rf_n((u+j\sigma_{AL}+R)/\sqrt V)$. Then
\begin{equation}
    \mathbb E[f_n(G_n)\mid Y^n]=p_{0,n}(U_n)+e_{0,n},\label{eq:revised-conditional-untilted}
\end{equation}
\begin{equation}
    \mathbb E[\ell_nf_n(G_n)\mid Y^n] =e^{B_n-J_Y/2}p_{1,n}(U_n)+e_{1,n},
    \label{eq:revised-conditional-tilted}
\end{equation}
where $\mathbb E|e_{0,n}|+\mathbb E|e_{1,n}|\le Cn^{-1/2}$ uniformly over such $f_n$. All three weights used here satisfy these conditions.
\end{lemma}

\begin{IEEEproof}
Put $c(y)=\operatorname{Cov}(A,L\mid Y=y)$ and $v(y)=\operatorname{Var}(A\mid Y=y)$. Under $\mathsf P_1$, \eqref{eq:revised-conditional-product-tilt} gives the exact mean
\begin{align}
    m_{1,n}(y) &=\frac{a(y)+n^{-1/2}\mathbb E[AL\mid Y=y]}{1+b(y)/\sqrt n}\\
    &=a(y)+\frac{c(y)}{\sqrt n(1+b(y)/\sqrt n)} =a(y)+n^{-1/2}c(y)+O(n^{-1}).
    \label{eq:revised-conditional-mean}
\end{align}

The variance follows by centering first at $a(y)$ and then subtracting the squared mean shift:
\begin{align}
    \operatorname{Var}_1(A\mid Y=y) &=v(y)+\frac{\operatorname{Cov}((A-a(y))^2,L\mid Y=y)} {\sqrt n(1+b(y)/\sqrt n)}\nonumber\\
    &\quad -\frac{c(y)^2}{n(1+b(y)/\sqrt n)^2} =v(y)+O(n^{-1/2}).
    \label{eq:revised-conditional-variance}
\end{align}

The expansions are uniform in $y$ because the alphabets are finite. Under $\mathsf P_0$, $m_{0,n}(y)=a(y)$ and the variance is $v(y)$. Let $\mu_{j,n}$ and $s_{j,n}^2$ be the conditional mean and variance of $n^{-1/2}\sum_iA_i$ under $\mathsf P_j$. Conditional independence yields
\begin{align}
    \mu_{j,n}&=U_n+\frac jn\sum_{i=1}^nc(Y_i)+O(n^{-1/2}),\\  s_{j,n}^2&=\frac1n\sum_{i=1}^nv(Y_i)+O(n^{-1/2}).\label{eq:revised-conditional-sum-moments}
\end{align}

For $j=0$, both remainders are zero. The bounded sample averages of $c(Y)$ and $v(Y)$ have means $\sigma_{AL}$ and $\sigma_A^2$ and variances $\operatorname{Var}(c(Y))/n$ and $\operatorname{Var}(v(Y))/n$. Hence
\begin{equation}
    \mathbb E|\mu_{j,n}-U_n-j\sigma_{AL}|^2 +\mathbb E|s_{j,n}^2-\sigma_A^2|^2\le C/n.\label{eq:revised-conditional-moments-L2}
\end{equation}

On $\{s_{j,n}^2\ge\sigma_A^2/2\}$, the conditional centered third absolute moments are uniformly bounded. The conditional Berry--Esseen error is at most
\begin{equation}
    \frac{C}{n^{3/2}s_{j,n}^3} \sum_{i=1}^n\mathbb E_j[|A_i-m_{j,n}(Y_i)|^3\mid Y^n] \le\frac C{\sqrt n}.
    \label{eq:revised-conditional-BE-step}
\end{equation}

Comparing $\mathcal N(\mu_{j,n},s_{j,n}^2)$ with $\mathcal N(U_n+j\sigma_{AL},\sigma_A^2)$, the mean-value theorem gives, uniformly in the threshold,
\begin{equation}
    K_{j,n}\le\frac C{\sqrt n} +C\big(|\mu_{j,n}-U_n-j\sigma_{AL}|+|s_{j,n}^2-\sigma_A^2|\big).\label{eq:revised-conditional-K-good}
\end{equation}

The uniform constants follow from bounded $\sup_x\phi(x)$ and $\sup_x|x|\phi(x)$, together with the variance lower bound. On the complementary event, $K_{j,n}\le1$. Chebyshev's inequality and \eqref{eq:revised-conditional-moments-L2} give
\begin{equation}
    \Pr\{s_{j,n}^2<\sigma_A^2/2\} \le\frac4{\sigma_A^4}\mathbb E|s_{j,n}^2-\sigma_A^2|^2\le C/n.
    \label{eq:revised-conditional-bad-event}
\end{equation}

Squaring \eqref{eq:revised-conditional-K-good} and averaging over the two events yields
\begin{align}
    \mathbb EK_{j,n}^2 \le{}&C/n+C\mathbb E|\mu_{j,n}-U_n-j\sigma_{AL}|^2 +C\mathbb E|s_{j,n}^2-\sigma_A^2|^2\nonumber\\
    &+\Pr\{s_{j,n}^2<\sigma_A^2/2\}\le C/n.
    \label{eq:revised-conditional-K-L2-proof}
\end{align}

Put $q_n(t)=f_n(t/\sqrt V)$, so that
$f_n(G_n)=q_n(\sqrt V G_n)$, and let
$F_{j,n}(t\mid Y^n)$ be the conditional CDF in
\eqref{eq:revised-conditional-K}.
Since $q_n$ is nonincreasing and left-continuous,
\begin{equation}
    q_n(s) = q_n(+\infty) +\int_{\mathbb R}\mathbf1\{s\le t\}\,d(-q_n)(t).
    \label{eq:revised-monotone-weight-representation}
\end{equation}
The positive measure $d(-q_n)$ records the decreases of $q_n$ and has total mass $q_n(-\infty)-q_n(+\infty)\le1$. Since the integrand is nonnegative, Tonelli's theorem allows us to interchange expectation and integration. Taking the conditional expectation gives
\begin{equation}
    \mathbb E_j[f_n(G_n)\mid Y^n] = q_n(+\infty) +\int_{\mathbb R} F_{j,n}(t\mid Y^n)\,d(-q_n)(t).
    \label{eq:revised-Stieltjes-conditional-expectation}
\end{equation}
The corresponding Gaussian expectation is
\begin{equation}
    p_{j,n}(U_n) = q_n(+\infty) +\int_{\mathbb R} \Phi\left(\frac{t-U_n-j\sigma_{AL}}{\sigma_A}\right) \,d(-q_n)(t).\label{eq:revised-Stieltjes-Gaussian-expectation}
\end{equation}
Subtracting these two identities cancels the constant term $q_n(+\infty)$ and gives
\begin{align}
    \mathbb E_j[f_n(G_n)\mid Y^n]-p_{j,n}(U_n) &=\int_{\mathbb R} \left[ F_{j,n}(t\mid Y^n) -\Phi\left(\frac{t-U_n-j\sigma_{AL}}{\sigma_A}\right) \right]d(-q_n)(t).\label{eq:revised-Stieltjes-step}
\end{align}

By the definition of $K_{j,n}$, the absolute difference between the two CDFs in the integrand is at most $K_{j,n}$. Together with the fact that the measure has total mass at most one, this yields
\begin{equation}
    \left| \mathbb E_j[f_n(G_n)\mid Y^n]-p_{j,n}(U_n) \right| \le K_{j,n}.
    \label{eq:revised-Stieltjes-bound}
\end{equation}

Taking $j=0$ and then taking expectations in
\eqref{eq:revised-Stieltjes-bound}, we use
$\mathbb E K_{0,n}\le(\mathbb E K_{0,n}^2)^{1/2}$ to obtain the untilted conditional expectation approximation
in \eqref{eq:revised-conditional-untilted}.

For the tilted identity, use
\begin{equation}
    \mathbb E[\ell_nf_n(G_n)\mid Y^n] =\ell_{Y,n}\mathbb E_1[f_n(G_n)\mid Y^n].\label{eq:revised-conditional-change-measure}
\end{equation}

After subtracting $e^{B_n-J_Y/2}p_{1,n}(U_n)$, the error is the sum of
\begin{align}
    e_{1,n} &=(\ell_{Y,n}-e^{B_n-J_Y/2})\mathbb E_1[f_n(G_n)\mid Y^n]\nonumber\\
    &\quad +e^{B_n-J_Y/2}\big(\mathbb E_1[f_n(G_n)\mid Y^n]-p_{1,n}(U_n)\big).
    \label{eq:revised-conditional-tilted-error}
\end{align}

The first term has mean absolute value at most $Cn^{-1/2}$ by Lemma~\ref{lem:revised-likelihood}. For the second,
\begin{equation}
    \mathbb E[e^{B_n-J_Y/2}K_{1,n}] \le(\mathbb Ee^{2B_n-J_Y})^{1/2}(\mathbb EK_{1,n}^2)^{1/2} \le Cn^{-1/2}.\label{eq:revised-conditional-weighted-error}
\end{equation}

The exponential-moment bound controls the first factor, and \eqref{eq:revised-conditional-K-L2} controls the second. This proves \eqref{eq:revised-conditional-tilted}.
\end{IEEEproof}

The multivariate CLT applied to $(A/\sqrt V,L,a(Y),b(Y))$ proves the joint limit in Lemma~\ref{lem:gaussian-limits}. For its conditional assertion, $R_n=n^{-1/2}\sum_iA_i-U_n$, so \eqref{eq:revised-conditional-K-L2} with $j=0$ gives
\begin{equation}
    \sup_t|\Pr\{R_n\le t\mid Y^n\}-\Phi(t/\sigma_A)| \xrightarrow{\mathbb P}0.\label{eq:revised-conditional-CLT}
\end{equation}

For the common joint Gaussian limit, $R=\sqrt V G-U$ has variance $\sigma_A^2$ and zero covariances with $(U,B)$, since $\mathbb E[A-a(Y)\mid Y]=0$. Also $\operatorname{Cov}(R,S)=\mathbb E[(A-a(Y))L]=\sigma_{AL}$.

Thus $R$ is independent of $(U,B)$, as the Gaussian formulas require. Taking all Gaussian variables from this joint limit also makes later identities such as $S=B$ precise.

\subsection{Replacement of the Three Weighted Terms}\label{app:revised-C-replacement}

Use the actual offset $z_{n,\epsilon}=(\log M_n-nI)/\sqrt{nV}=z_\epsilon+O(n^{-1/2})$. Viewed as functions of the normalized information density, the exact $n$-letter weights are
\begin{align}
    t_n(g)&=\sqrt{nV}(g-z_{n,\epsilon})+\tau_n,\\
    \alpha_n^{\rm hard}(g)&=\mathbf1\{t_n(g)\le0\},\\
    \alpha_n^{\rm clip}(g)&=e^{-\max(t_n(g),0)/2},\\
    \alpha_n^{\rm post}(g)&=(1+e^{t_n(g)})^{-1}.\label{eq:revised-exact-scalar-weights}
\end{align}

The quantities $T_{n,\mathrm{ex}}^\star$,
$D_{n,\mathrm{ex}}^\star$, and $R_{n,\mathrm{ex}}^\star$ denote the exact weighted channel terms expressed under the
baseline joint product law $P_{XY}^{n}$ using the actual offset $z_{n,\epsilon}$.
The quantities $\widehat T_n^\star$, $\widehat D_n^\star$, and $\widehat R_n^\star$ are their Gaussian counterparts
at $z_{n,\epsilon}$, while $T_n^\star$, $D_n^\star$, and $R_n^\star$ are the Gaussian terms in the main text at $z_\epsilon$. We first control the Gaussian replacement and then the change of offset from $z_{n,\epsilon}$ to $z_\epsilon$. Under $P_{XY}^n$, conditioning on $Y^n$ and using $\bar W_n^n=\ell_nW^n$ gives
\begin{equation}
    T_{n,\rm ex}^\star =\frac12\mathbb E\left|\mathbb E[(1-\ell_n)\alpha_n^\star(G_n)\mid Y^n]\right|.\label{eq:revised-low-exact}
\end{equation}

For each choice $\star$, apply Lemma~\ref{lem:revised-conditional-normal} with $f_n=\alpha_n^\star$ and use its $p_{0,n}$ and $p_{1,n}$. Subtracting the two conditional identities and using $\big||x|-|y|\big|\le|x-y|$ yields the quantitative estimate
\begin{equation}
    \left|T_{n,\rm ex}^\star -\frac12\mathbb E|p_{0,n}(U_n)-e^{B_n-J_Y/2}p_{1,n}(U_n)|\right| \le\frac12\mathbb E(|e_{0,n}|+|e_{1,n}|)\le Cn^{-1/2}.
    \label{eq:revised-low-conditionally-replaced}
\end{equation}

The three weights are log-concave in the extended sense: their logarithms are zero on a half-line and $-\infty$ elsewhere, $-\max(t_n,0)/2$, or $-\log(1+e^{t_n})$. For $j=0,1$, the integrand in
\begin{equation}
    p_{j,n}(u)=\int_{\mathbb R} \alpha_n^\star\left(\frac{u+j\sigma_{AL}+r}{\sqrt V}\right) \frac1{\sigma_A}\phi(r/\sigma_A)\,dr
    \label{eq:revised-smoothed-weight-integral}
\end{equation}
is jointly log-concave in $(u,r)$. Marginalization preserves log-concavity \cite[Thm.~6]{Prekopa1973}, so $p_{j,n}$ is positive and log-concave.

The remaining approximation concerns an absolute difference of two conditional expectations. Since the weights become increasingly steep with $n$, we use functions with convex superlevel sets to apply Lemma~\ref{lem:revised-convex-tilt}. The identity below reduces the task to two weighted expectations and their pointwise minimum.
\begin{align}
    |p_{0,n}(u)-e^{b-J_Y/2}p_{1,n}(u)| &=p_{0,n}(u)+e^{b-J_Y/2}p_{1,n}(u)-2\psi_n(u,b),\\
    \psi_n(u,b)&=\min\{p_{0,n}(u),e^{b-J_Y/2}p_{1,n}(u)\}.\label{eq:revised-low-absolute-decomposition}
\end{align}

The ordinary bound in Lemma~\ref{lem:revised-convex-tilt} controls the first term by layer cake. For the exponential term, apply its tilted bound with $Z=(a(Y),b(Y))^\top$ and $v=(0,1)^\top$. Then $Z_n=(U_n,B_n)^\top$, $Z_\infty=(U,B)^\top$, and $v^\top\Sigma v=J_Y$. Explicitly,
\begin{align}
    &\left|\mathbb E[e^{B_n-J_Y/2}p_{1,n}(U_n)] -\mathbb E[e^{B-J_Y/2}p_{1,n}(U)]\right|\nonumber\\
    &\quad\le\int_0^1\left| \mathbb E[e^{B_n-J_Y/2}\mathbf1\{p_{1,n}(U_n)\ge t\}] -\mathbb E[e^{B-J_Y/2}\mathbf1\{p_{1,n}(U)\ge t\}]\right|dt \le Cn^{-1/2}.
    \label{eq:revised-low-exponential-layer}
\end{align}

The sets $\{(u,b):p_{j,n}(u)\ge t\}$ are convex cylinders. For $0<t<1$, the superlevel set of $\psi_n$ is
\begin{equation}
    \mathcal K_{n,t} =\left\{(u,b):p_{0,n}(u)\ge t,\quad b\ge J_Y/2+\log t-\log p_{1,n}(u)\right\}.\label{eq:revised-low-convex-level-set}
\end{equation}

The first constraint is convex by log-concavity, and the second is the epigraph of a convex function. Their intersection
is convex. Since $0\le\psi_n\le1$, the ordinary convex-set bound gives
\begin{align}
    |\mathbb E\psi_n(U_n,B_n)-\mathbb E\psi_n(U,B)| &\le\int_0^1\left|\Pr\{(U_n,B_n)\in\mathcal K_{n,t}\} -\Pr\{(U,B)\in\mathcal K_{n,t}\}\right|dt\\
    &\le Cn^{-1/2}.\label{eq:revised-low-minimum-layer}
\end{align}

Using the decomposition above and the three estimates, we obtain
\begin{equation}
    \Big|\mathbb E\big|p_{0,n}(U_n) -e^{B_n-J_Y/2}p_{1,n}(U_n)\big|-\mathbb E\big|p_{0,n}(U) -e^{B-J_Y/2}p_{1,n}(U)\big|\Big|\le Cn^{-1/2}.
    \label{eq:revised-low-three-errors}
\end{equation}

Combining this estimate with \eqref{eq:revised-low-conditionally-replaced} gives
\begin{equation}
    |T_{n,\rm ex}^\star-\widehat T_n^\star|\le Cn^{-1/2},\qquad \widehat T_n^\star=\frac12\mathbb E_{U,B} |p_{0,n}(U)-e^{B-J_Y/2}p_{1,n}(U)|.
    \label{eq:revised-low-replaced}
\end{equation}

For the remaining terms, define the actual-offset weights
\begin{align}
    \widehat\omega_{D,n}^{\rm hard}(g) &=\mathbf1\{g\ge z_{n,\epsilon}+r_n\},\\
    \widehat\omega_{D,n}^\star(g) &=1-\alpha_n^\star(g), \qquad\star\in\{{\rm clip},{\rm post}\}.\label{eq:revised-high-exact-weights}
\end{align}
\begin{equation}
    \widehat\mu_{n,\epsilon}^\star(g) =(1-\alpha_n^\star(g))\mathbf1\{g<z_{n,\epsilon}+r_n\}.\label{eq:revised-residual-exact-weight}
\end{equation}

Thus the exact high-density and residual terms are
\begin{align}
    D_{n,\rm ex}^\star&=\frac12\mathbb E[ \widehat\omega_{D,n}^\star(G_n)|1-\ell_n|],\\
    R_{n,\rm ex}^\star&=\frac12\mathbb E[ \widehat\mu_{n,\epsilon}^\star(G_n)|1-\ell_n|].\label{eq:revised-high-exact}
\end{align}

Their actual-offset Gaussian counterparts are
\begin{align}
    \widehat D_n^\star&=\frac12\mathbb E[ \widehat\omega_{D,n}^\star(G)|1-e^{S-J_{XY}/2}|],\\
    \widehat R_n^\star&=\frac12\mathbb E[ \widehat\mu_{n,\epsilon}^\star(G)|1-e^{S-J_{XY}/2}|].\label{eq:revised-high-Gaussian-actual}
\end{align}

Each of these weights has convex superlevel sets in $g$. For a residual weight, the increasing function $1-\alpha_n^\star$ is restricted to $g<z_{n,\epsilon}+r_n$, so its superlevel sets are intervals or empty sets. For a generic such weight $\omega$, first replace the exact likelihood:
\begin{equation}
    \left|\mathbb E[\omega(G_n)|1-\ell_n|] -\mathbb E[\omega(G_n)|1-e^{S_n-J_{XY}/2}|]\right| \le\mathbb E|\ell_n-e^{S_n-J_{XY}/2}|\le Cn^{-1/2}.
    \label{eq:revised-joint-likelihood-error}
\end{equation}

Then split the absolute value at $s=J_{XY}/2$:
\begin{align}
    \omega(g)|1-e^{s-J_{XY}/2}| &=\omega(g)\mathbf1\{s\le J_{XY}/2\} -e^{s-J_{XY}/2}\omega(g)\mathbf1\{s\le J_{XY}/2\}\nonumber\\
    &\quad +e^{s-J_{XY}/2}\omega(g)\mathbf1\{s>J_{XY}/2\} -\omega(g)\mathbf1\{s>J_{XY}/2\}.\label{eq:revised-joint-absolute-split}
\end{align}

For every layer $t\in(0,1)$, the sets $\{(g,s):\omega(g)\ge t,\ s\le J_{XY}/2\}$ and $\{(g,s):\omega(g)\ge t,\ s>J_{XY}/2\}$ are intersections of convex cylinders and half-spaces. Apply \eqref{eq:revised-convex-ordinary} to the first and fourth terms, and \eqref{eq:revised-convex-tilted} with $v=(0,1)^\top$ to the second and third, using $Z=(A/\sqrt V,L)^\top$. Here $Z_n=(G_n,S_n)^\top$, $Z_\infty=(G,S)^\top$, and $v^\top\Sigma v=J_{XY}$. Each integrated error is at most $Cn^{-1/2}$. Hence
\begin{equation}
    |D_{n,\rm ex}^\star-\widehat D_n^\star| +|R_{n,\rm ex}^\star-\widehat R_n^\star|\le Cn^{-1/2}.
    \label{eq:revised-high-replaced}
\end{equation}

The bounds are uniform over all convex sets, including these $n$-dependent level sets. No derivative bound on the weights is required, so their increasing steepness and singular Gaussian covariances do not alter the error order.

\subsection{Transition Remainders and Assembly}\label{app:revised-C-assembly}

Gaussian conditioning gives $S\mid G=g\sim\mathcal N(k_Xg,v_X)$, including $v_X=0$. Therefore
\begin{equation}
    \widehat R_n^\star=\frac12\int_{\mathbb R} \widehat\mu_{n,\epsilon}^\star(g) h(k_Xg-J_{XY}/2,v_X)\phi(g)\,dg.
    \label{eq:revised-residual-integral}
\end{equation}

Using $h(m,v)\le1+e^{m+v/2}$ and $v_X=J_{XY}-k_X^2$, obtain the uniform envelope
\begin{align}
    h(k_Xg-J_{XY}/2,v_X)\phi(g) &\le (1+e^{k_Xg-k_X^2/2})\phi(g)\\
    &=\phi(g)+\phi(g-k_X)\le\frac2{\sqrt{2\pi}}.\label{eq:revised-residual-density-envelope}
\end{align}

The hard and clipped residual weights vanish below $z_{n,\epsilon}-r_n$ and above $z_{n,\epsilon}+r_n$. They are therefore bounded by an interval indicator of length $2r_n$. The posterior-type residual weight has an additional left tail. On that tail,
\begin{equation}
    1-\alpha_n^{\rm post}(g) =\frac{e^{t_n(g)}}{1+e^{t_n(g)}} \le e^{\sqrt{nV}(g-z_{n,\epsilon}+r_n)},\qquad g\le z_{n,\epsilon}-r_n.\label{eq:revised-posterior-left-tail}
\end{equation}

Integrating this exponential upper bound gives
\begin{equation}
    \int_{-\infty}^{z_{n,\epsilon}-r_n} e^{\sqrt{nV}(g- z_{n,\epsilon}+r_n)}\,dg=\frac1{\sqrt{nV}}.\label{eq:revised-posterior-tail-integral}
\end{equation}

Combining \eqref{eq:revised-residual-density-envelope}--\eqref{eq:revised-posterior-tail-integral} yields
\begin{align}
    \widehat R_n^{\rm hard},\ \widehat R_n^{\rm clip} &\le\frac{2r_n}{\sqrt{2\pi}}, \label{eq:revised-transition-bounds-hard-clip}\\
    \widehat R_n^{\rm post} &\le\frac{2r_n}{\sqrt{2\pi}}+\frac1{\sqrt{2\pi nV}}. \label{eq:revised-transition-bounds}
\end{align}

For $\tau_n=2\log n$, these are $O(\log n/\sqrt n)$. Also, \eqref{eq:revised-likelihood-second-moment} implies $\gamma_n=(1+J_{XY}/n)^{n/2}\le e^{J_{XY}/2}$. Corollary~\ref{cor:lower} applied to the exact $n$-letter terms gives
\begin{equation}
    T_{n,\rm ex}^{\rm hard}+D_{n,\rm ex}^{\rm hard}-R_{n,\rm ex}^{\rm hard}-3n^{-2}\le\bar d_{\mathcal C_n}\le T_{n,\rm ex}^{\rm hard}+D_{n,\rm ex}^{\rm hard}+R_{n,\rm ex}^{\rm hard}+\frac{1+\gamma_n}{2n}.
    \label{eq:revised-exact-hard-bound}
\end{equation}

It remains to change the actual offset $z_{n,\epsilon}$ to $z_\epsilon$, as used by the Gaussian proxies in the main text. Let $p_{j,n}^{(z)}$ denote $p_{j,n}$ with offset $z$. Each weight is a translate of its zero-offset version, with total variation one. Its Stieltjes representation makes $p_{j,n}^{(z)}$ a probability mixture of Gaussian CDFs with arguments $(\sqrt V(z+t)-u-j\sigma_{AL})/\sigma_A$. Since each CDF has derivative in $z$ bounded by $\sqrt V/(\sigma_A\sqrt{2\pi})$, uniformly in $t$ and $u$,
\begin{equation}
    \sup_u|p_{j,n}^{(z+h)}(u)-p_{j,n}^{(z)}(u)| \le\frac{\sqrt V}{\sigma_A\sqrt{2\pi}}|h|.\label{eq:revised-low-offset-Lipschitz}
\end{equation}

Together with $\mathbb Ee^{B-J_Y/2}=1$, this gives the same bound for the low-density term. For a monotone weight $f$ taking values in $[0,1]$, its Stieltjes representation also gives
\begin{equation}
    \int_{\mathbb R}|f(g-h)-f(g)|\,dg \le |h|\bigl|f(-\infty)-f(+\infty)\bigr|\le|h|.\label{eq:revised-weight-translation-L1}
\end{equation}

For a residual weight, translating both the soft weight and its cutoff costs at most $2|h|$ in $L^1$: the weight contributes at most $|h|$, and the cutoff changes on an interval of length $|h|$. Multiplying by \eqref{eq:revised-residual-density-envelope} gives, with $h=z_{n,\epsilon}-z_\epsilon$,
\begin{equation}
    |\widehat T_n^\star-T_n^\star| +|\widehat D_n^\star-D_n^\star| +|\widehat R_n^\star-R_n^\star| \le C|z_{n,\epsilon}-z_\epsilon|\le Cn^{-1/2}.\label{eq:revised-rounding}
\end{equation}

Thus, \eqref{eq:revised-low-replaced}, \eqref{eq:revised-high-replaced}, and \eqref{eq:revised-rounding} control replacing each exact term with its main-text Gaussian proxy. For the hard weight, the conditional Gaussian integral equals $\Phi((\sqrt V(z_\epsilon-r_n)-u-j\sigma_{AL})/\sigma_A)$; for the clipped and posterior-type weights it is precisely the inner expectation over $R$ in Theorem~\ref{thm:gaussian-n-letter-bounds}. Substituting these estimates into the exact bounds from Appendix~\ref{app:revised-B} gives, for all sufficiently large $n$,
\begin{equation}
    T_n^{\rm hard}+D_n^{\rm hard}-R_n^{\rm hard}-Cn^{-1/2}\le\bar d_{\mathcal C_n}\le T_n^{\rm hard}+D_n^{\rm hard}+R_n^{\rm hard}+Cn^{-1/2}.
    \label{eq:revised-final-hard-Gaussian}
\end{equation}
\begin{equation}
    T_n^\star+D_n^\star-2R_n^\star-Cn^{-1/2}\le\bar d_{\mathcal C_n}\le T_n^\star+D_n^\star+Cn^{-1/2},\qquad\star\in\{{\rm clip},{\rm post}\}.
    \label{eq:revised-final-soft-Gaussian}
\end{equation}

The constants can be enlarged to cover all terms and may differ between bounds and constructions. Consequently, writing $O(n^{-1/2})$ in these inequalities means a nonnegative remainder bounded by $Cn^{-1/2}$, exactly as specified in Theorem~\ref{thm:gaussian-n-letter-bounds}.

\section{Proofs of Theorem~\ref{thm:unified-second-order-limit} and Corollary~\ref{Coro:direction}}
\subsection{Proof of Theorem~\ref{thm:unified-second-order-limit}}\label{app:revised-D-A}
Suppose $z_{n,\epsilon}\to z_\epsilon$, $\tau_n\to\infty$, and $\tau_n=o(\sqrt n)$. For all three weights,
$\alpha_n^\star(g)\to\mathbf1\{g<z_\epsilon\}$ for $g\ne z_\epsilon$. Since $\sigma_A>0$, the conditional Gaussian variable has no atom at the threshold, and dominated convergence in its inner expectation gives
\begin{equation}
    p_{j,n}(U)\longrightarrow \Phi\left(\frac{\sqrt Vz_\epsilon-U-j\sigma_{AL}}{\sigma_A}\right), \qquad j=0,1.\label{eq:revised-low-Gaussian-limit}
\end{equation}

Dominated convergence applies: the low-density integrand is bounded by $1+e^{B-J_Y/2}$, with expectation two, and the high-density integrand by the integrable $|1-e^{S-J_{XY}/2}|$, with $\Pr\{G=z_\epsilon\}=0$. Thus $\widehat T_n^\star\to T(\epsilon)$ and $\widehat D_n^\star\to D(\epsilon)$. Equations~\eqref{eq:revised-transition-bounds-hard-clip}--\eqref{eq:revised-transition-bounds} give $\widehat R_n^\star\to0$; the one-shot and replacement penalties vanish. Squeezing the bounds proves $\bar d_{\mathcal C_n}\to
F(\epsilon)=T(\epsilon)+D(\epsilon)$ for all three constructions.

For the quantitative conclusion, define the threshold-parametrized functions $\mathcal T(z):=T(\Phi(z))$ and $\mathcal D(z):=D(\Phi(z))$ for $z\in\mathbb R$.
For $z_1<z_2$, the absolute-value inequality and monotonicity of the conditional CDFs give
\begin{align}
    |\mathcal T(z_2)-\mathcal T(z_1)| &\le\frac12\big\{\Phi(z_2)-\Phi(z_1) +\Phi(z_2-k_X)-\Phi(z_1-k_X)\big\}\label{eq:revised-T-threshold-Lipschitz}\\
    &\le\frac{|z_2-z_1|}{\sqrt{2\pi}}.
\end{align}

For the exponentially weighted CDF, Gaussian tilting shifts $U$ by $C_Y=\mathbb E[a(Y)b(Y)]$. The residual shift adds $\sigma_{AL}$, and $C_Y+\sigma_{AL}=A_0=\sqrt V k_X$, which explains $z-k_X$ in \eqref{eq:revised-T-threshold-Lipschitz}. Combining the integral representation of $\mathcal D$ with \eqref{eq:revised-residual-density-envelope} gives
\begin{equation}
    |\mathcal D(z_2)-\mathcal D(z_1)|\le\frac{|z_2-z_1|}{\sqrt{2\pi}}.
    \label{eq:revised-D-threshold-Lipschitz}
\end{equation}

The actual-offset hard Gaussian terms are $\widehat T_n^{\rm hard}=\mathcal T(z_{n,\epsilon}-r_n)$ and $\widehat D_n^{\rm hard}=\mathcal D(z_{n,\epsilon}+r_n)$. Comparing their sum with $F(\epsilon)$ costs $C(|z_{n,\epsilon}-z_\epsilon|+r_n)$. The exact hard bound, its replacement errors, and its residual estimate therefore give
\begin{equation}
    |\bar d_{\mathcal C_n}-F(\epsilon)| \le C\left[\frac{1+\tau_n}{\sqrt n}+e^{-\tau_n/2} +|z_{n,\epsilon}-z_\epsilon|\right].\label{eq:revised-limit-quantitative}
\end{equation}

Under the bounded-offset scaling, $|z_{n,\epsilon}-z_\epsilon|=O(n^{-1/2})$. Setting $\tau_n=2\log n$ proves $\bar d_{\mathcal C_n}=F(\epsilon)+O(\log n/\sqrt n)$. Adding $\log n$ to $\log M_n$ shifts the offset by $\log n/\sqrt{nV}=o(1)$, leaving the limit unchanged.

\subsection{Proof of Corollary~\ref{Coro:direction}}\label{app:revised-D-B}
Full support ensures that both $\bar W_{n,+}$ and $\bar W_{n,-}$ are valid channels for all sufficiently large $n$. Use the jointly Gaussian vector $(G,S,U,B)$ associated with $+W_\theta$. Under direction reversal, this vector becomes $(G,-S,U,-B)$, while $\sigma_{AL}$ changes sign and $J_{XY}$, $J_Y$, $V$, and $\sigma_A^2$ remain unchanged.

For the high-information-density term, Gaussian exponential tilting, as in~\eqref{eq:revised-gaussian-tilt}, gives
\begin{equation}
    \mathbb E[e^{-S-J_{XY}/2}f(G,S)]=\mathbb E[f(G-k_X,S-J_{XY})],
\end{equation}
because $\operatorname{Cov}(G,S)=k_X$. Then, it follows that
\begin{align}
    2D_-(\Phi(z)) &=\mathbb E\!\left[|1-e^{-S-J_{XY}/2}|\mathbf 1\{G\ge z\}\right]\\
    &=\mathbb E\!\left[e^{-S-J_{XY}/2}|1-e^{S+J_{XY}/2}|\mathbf 1\{G\ge z\}\right]\\
    &=\mathbb E\!\left[|1-e^{S-J_{XY}/2}|\mathbf 1\{G\ge z+k_X\}\right]\\
    &=2D_+(\Phi(z+k_X)).
\end{align}

For the low-information-density term, define
\begin{equation}
    p_z(u):=\Phi\!\left(\frac{\sqrt Vz-u}{\sigma_A}\right).
\end{equation}
The covariance decomposition~\eqref{eqn:AL-dec} gives
\begin{equation}
    \operatorname{Cov}(U,B)=\mathbb E [a(Y)b(Y)]=A_0-\sigma_{AL}.
\end{equation}
Accordingly, exponential tilting by $e^{-B-J_Y/2}$ shifts $(U,B)$ to $(U-A_0+\sigma_{AL},\;B-J_Y)$. Then, applying this identity to the expression in Theorem~\ref{thm:unified-second-order-limit} yields
\begin{align}
    2T_-(\Phi(z)) &=\mathbb E\left|p_z(U)-e^{-B-J_Y/2}p_z(U-\sigma_{AL})\right|\\
    &=\mathbb E\!\left[e^{-B-J_Y/2} \left|e^{B+J_Y/2}p_z(U)-p_z(U-\sigma_{AL})\right|\right]\\
    &=\mathbb E\left|e^{B-J_Y/2}p_z(U-A_0+\sigma_{AL})-p_z(U-A_0)\right|\\
    &=\mathbb E\left|p_{z+k_X}(U)-e^{B-J_Y/2}p_{z+k_X}(U+\sigma_{AL})\right|\\
    &=2T_+(\Phi(z+k_X)).
\end{align}
The penultimate equality uses $A_0=\sqrt V\,k_X$. Adding the two component identities proves \eqref{eq:reversal-total}; setting $A_0=0$ proves the final assertion. The tilting identities hold for singular Gaussian laws as well, and Gaussian exponential integrability ensures all expectations are finite. No additional nondegeneracy assumption is required.

\section{Proofs of Detection-Term Properties}\label{app:revised-E}

\subsection{Finite-Blocklength Comparisons}\label{app:revised-E-comparisons}

Define the Gaussian-proxy detection weights by
\begin{align}
    \omega_{D,n}^{\rm hard}(g) &=\mathbf1\{g\ge z_\epsilon+r_n\},\\
    \omega_{D,n}^\star(g) &=1-\alpha_{n,\epsilon}^\star(g), \qquad\star\in\{{\rm clip},{\rm post}\}.
    \label{eq:revised-proxy-detection-weight}
\end{align}

Conditioning on $G=g$ gives, including $v_X=0$,
\begin{equation}
    D_n^\star=\frac12\int_{\mathbb R}\omega_{D,n}^\star(g) h(k_Xg-J_{XY}/2,v_X)\phi(g)\,dg.\label{eq:revised-D-proxy-integral}
\end{equation}

These unhatted weights use $z_\epsilon$, as in the main text.
Pointwise, $\alpha_{n,\epsilon}^{\rm clip}\ge\alpha_{n,\epsilon}^{\rm hard}$
and $\alpha_{n,\epsilon}^{\rm clip}\ge\alpha_{n,\epsilon}^{\rm post}$.
For the latter inequality, put
$t=\sqrt{nV}(g-z_\epsilon+r_n)$ and use $e^{-t/2}\ge(1+e^t)^{-1}$ when $t>0$; when $t\le0$, the clipped weight equals one. Integrating against the nonnegative density gives
\begin{equation}
    D_n^{\rm clip}\le D_n^{\rm post},\qquad D_n^{\rm clip}\le D_n^{\rm hard}+R_n^{\rm hard}.\label{eq:revised-D-ordering}
\end{equation}

The extra hard residual is necessary because the hard $D$ term begins at the upper threshold, whereas $1-\alpha_{n,\epsilon}^{\rm hard}$ begins at the lower threshold. The residual weights are $\mu_{n,\epsilon}^\star=(1-\alpha_{n,\epsilon}^\star)\mathbf1\{g<z_\epsilon+r_n\}$. The same pointwise comparisons imply $\mu_{n,\epsilon}^{\rm clip}\le\mu_{n,\epsilon}^{\rm hard},\mu_{n,\epsilon}^{\rm post}$. Integrating in \eqref{eq:revised-residual-integral}, now with offset $z_\epsilon$, proves $R_n^{\rm clip}\le R_n^{\rm hard},R_n^{\rm post}$.

\subsection{Computable Forms of the Limiting High-Density Term}\label{app:revised-E-computable}

For $Z\sim\mathcal N(m,v)$ with $v>0$, completing the square gives
\begin{equation}
    \mathbb E[e^Z\mathbf1\{Z\le0\}] =e^{m+v/2}\Phi\left(-\frac{m+v}{\sqrt v}\right).\label{eq:revised-truncated-exponential}
\end{equation}

Split $|1-e^Z|$ at zero and use $\Pr\{Z\le0\}=\Phi(-m/\sqrt v)$ to obtain
\begin{equation}
    h(m,v)=1-2\Phi\left(\frac m{\sqrt v}\right) +e^{m+v/2}\left\{2\Phi\left(\frac{m+v}{\sqrt v}\right)-1\right\},\qquad v>0.
    \label{eq:revised-h-closed}
\end{equation}

For $v=0$, $h(m,0)=|1-e^m|$. Conditioning on $G$ yields
\begin{equation}
    D(\epsilon)=\frac12
    \int_{z_\epsilon}^\infty h(k_Xg-J_{XY}/2,v_X)\phi(g)\,dg.
    \label{eq:revised-D-limit-integral}
\end{equation}

For $J_{XY}>0$, use $t_X$ and $\rho_X$ from the main text. Splitting at $S=J_{XY}/2$ and applying Gaussian tilting gives
\begin{align}
    2D(\epsilon)&=\Pr\{G\ge z_\epsilon,S/\sqrt{J_{XY}}\le t_X\} -\Pr\{G\ge z_\epsilon-k_X,S/\sqrt{J_{XY}}\le-t_X\}\nonumber\\
    &\quad +\Pr\{G\ge z_\epsilon-k_X,S/\sqrt{J_{XY}}>-t_X\} -\Pr\{G\ge z_\epsilon,S/\sqrt{J_{XY}}>t_X\}.
    \label{eq:revised-D-four-probabilities}
\end{align}
Writing these four probabilities through $\Phi_2$ gives
\begin{align}
    D(\epsilon)&=2\Phi(t_X)-1+\frac12\{\Phi(z_\epsilon)-\Phi(z_\epsilon-k_X)\}\nonumber\\
    &\quad-\Phi_2(z_\epsilon,t_X;\rho_X) +\Phi_2(z_\epsilon-k_X,-t_X;\rho_X).
    \label{eq:revised-D-bivariate-closed}
\end{align}

For singular correlations, use $\Phi_2(x,y;1)=\Phi(\min(x,y))$ and $\Phi_2(x,y;-1)=\max\{\Phi(x)+\Phi(y)-1,0\}$. If $J_{XY}=0$, the two channels agree on the active input alphabet, all detection terms vanish, and $\rho_X$ need not be defined.

\subsection{Monotonicity, Convexity, and Concavity}\label{app:revised-E-curvature}

From \eqref{eq:revised-D-limit-integral} and $dz_\epsilon/d\epsilon=1/\phi(z_\epsilon)$,
\begin{equation}
    D'(\epsilon)=-\frac12h(k_Xz_\epsilon-J_{XY}/2,v_X)\le0.\label{eq:revised-D-derivative}
\end{equation}

When $v_X>0$, differentiating \eqref{eq:revised-h-closed} gives
\begin{equation}
    h_m(m,v)=e^{m+v/2}\left\{2\Phi\left(\frac{m+v}{\sqrt v}\right)-1\right\}.\label{eq:revised-h-derivative}
\end{equation}

The density terms cancel because $e^{m+v/2}\phi((m+v)/\sqrt v)=\phi(m/\sqrt v)$. For $k_X\ne0$, therefore,
\begin{align}
    D''(\epsilon)&=-\frac{k_X}{2\phi(z_\epsilon)} h_m(k_Xz_\epsilon-J_{XY}/2,v_X),\\
    \operatorname{sgn}D''(\epsilon)&=-\operatorname{sgn}(z_\epsilon-z_D), \qquad z_D=\frac{k_X^2-J_{XY}/2}{k_X}.
    \label{eq:revised-D-second-derivative}
\end{align}

Indeed, $k_Xz_\epsilon-J_{XY}/2+v_X=k_X(z_\epsilon-z_D)$, so the sign is independent of the sign of $k_X$. This proves convexity below $\Phi(z_D)$ and concavity above it.

If $v_X=0$ and $k_X\ne0$, then $J_{XY}=k_X^2$ and $m(z)=k_X(z-k_X/2)$. For $m\ne0$, $h_m(m,0)=e^m\operatorname{sgn}(m)$, giving the same sign rule with $z_D=k_X/2$. The one-sided second derivatives at the transition are $|k_X|/(2\phi(z_D))$ and its negative. Thus $D$ is continuously differentiable but not twice differentiable there. Finally, if $k_X=0$, the $h$ factor is independent of $g$, and $D$ is affine. This proves all curvature cases in the main text.

\section{Proofs of Corollaries~\ref{cor:linear-closed-form}--\ref{cor:matched-residual-perturbation}}\label{app:revised-F}

\subsection{Corollary~\ref{cor:linear-closed-form}: Linear Case}

If $A_0=C_Y=0$, then $\sigma_{AL}=0$, $G$ is independent of $S$, and $U$ is independent of $B$. The Gaussian identity
\begin{equation}
    \frac12\mathbb E|1-e^{Z-J/2}|=2\Phi(\sqrt J/2)-1, \qquad Z\sim\mathcal N(0,J),\quad J\ge0,
    \label{eq:revised-Gaussian-TV-identity}
\end{equation}
follows from the zero-threshold split in Appendix~\ref{app:revised-E-computable}. Using $(U+R)/\sqrt V\sim\mathcal N(0,1)$ gives
\begin{align}
    D(\epsilon)&=(1-\epsilon)\{2\Phi(\sqrt{J_{XY}}/2)-1\},\\
    T(\epsilon)&=\epsilon\{2\Phi(\sqrt{J_Y}/2)-1\}.\label{eq:revised-linear-components}
\end{align}

Their sum proves Corollary~\ref{cor:linear-closed-form}.

\subsection{Corollary~\ref{cor:residual-orthogonality}: Residual Orthogonality}

If $\sigma_{AL}=0$, then $A_0=C_Y$ and the two conditional Gaussian probabilities in $T$ coincide. Since $R$ is independent of $(U,B)$,
\begin{equation}
    T(\epsilon)=\frac12\mathbb E[ \mathbf1\{(U+R)/\sqrt V\le z_\epsilon\}|1-e^{B-J_Y/2}|].\label{eq:revised-residual-orthogonal-T}
\end{equation}

For $J_Y>0$, the pair $((U+R)/\sqrt V,B/\sqrt{J_Y})$ has correlation $\rho_Y$. The calculation in Appendix~\ref{app:revised-E-computable}, now on a lower half-line, gives
\begin{equation}
    T(\epsilon)=
    \Phi_2(z_\epsilon,t_Y;\rho_Y)-\Phi_2(z_\epsilon-k_Y,-t_Y;\rho_Y)+\frac12\{\Phi(z_\epsilon-k_Y)-\Phi(z_\epsilon)\}.
    \label{eq:revised-residual-orthogonal-closed}
\end{equation}
If $J_Y=0$, then $B=0$ and $T=0$. This proves Corollary~\ref{cor:residual-orthogonality}.

\subsection{Corollary~\ref{cor:zero-output-perturbation}: Zero Output Perturbation}

If $b(Y)=0$, then $B=0$, $C_Y=J_Y=0$, and $\sigma_{AL}=A_0$. The difference of the two Gaussian CDFs in $T$ has a fixed sign. Move the absolute value outside the expectation and use $(U+R)/\sqrt V\sim\mathcal N(0,1)$ to obtain
\begin{equation}
    T(\epsilon)=\frac12|\Phi(z_\epsilon)-\Phi(z_\epsilon-k_X)|.\label{eq:revised-zero-output-T}
\end{equation}

Also, $P_X\bar W_n=P_Y$ exactly, so marginals are preserved. If $J_{XY}>0$, then $D(\epsilon)>0$ for every finite threshold: the integrand in \eqref{eq:revised-D-limit-integral} is positive except possibly at one point in the singular case. Thus zero total distance occurs only at the endpoint $\epsilon\uparrow1$. If $J_{XY}=0$, the entire profile is zero. This proves Corollary~\ref{cor:zero-output-perturbation}.

\subsection{Corollary~\ref{cor:pure-output-perturbation}: Pure Output Perturbation}\label{appidex:E-D}

If $L=b(Y)$, then $S_n=B_n$ exactly. The common joint Gaussian limit therefore satisfies $S=B$, while $\sigma_{AL}=0$ and $J_{XY}=J_Y$. Hence
\begin{align}
    T(\epsilon)&=\frac12\mathbb E[\mathbf1\{G<z_\epsilon\}|1-e^{B-J_Y/2}|],\\
    D(\epsilon)&=\frac12\mathbb E[\mathbf1\{G\ge z_\epsilon\}|1-e^{B-J_Y/2}|].
    \label{eq:revised-pure-output-components}
\end{align}

Their sum equals $2\Phi(\sqrt{J_Y}/2)-1$ by \eqref{eq:revised-Gaussian-TV-identity}. In fact, for every codebook, $Q_{1,\mathcal C_n}=\ell_{Y,n}Q_{0,\mathcal C_n}$ pointwise. Since $\mathbb E_{\mathcal C_n}Q_{0,\mathcal C_n}=P_Y^n$, averaging the absolute discrepancy gives, for every integer $M_n$,
\begin{equation}
    \bar d_{\mathcal C_n} =\frac12\sum_{y^n}P_Y^n(y^n)|1-\ell_{Y,n}(y^n)| =d(P_Y^n,P_{Y,n}^n).
    \label{eq:revised-pure-output-finite-n}
\end{equation}

This is an ensemble identity; an individual codebook need not have distance equal to this average. Corollary~\ref{cor:pure-output-perturbation} follows.

\subsection{Corollary~\ref{cor:output-information-regularity}: Constant Conditional Mean
Information Density}

If $\operatorname{Var}(a(Y))=0$, then $a(Y)=0$, $U=C_Y=0$, $\sigma_A^2=V$, and $\sigma_{AL}=A_0$. Thus $T=\frac12\mathbb E|\epsilon-q_\epsilon e^{B-J_Y/2}|$. For $J_Y>0$, split at $B=\log(\epsilon/q_\epsilon)+J_Y/2$ and tilt the exponential terms. The standardized untilted and tilted thresholds are $r_\epsilon$ and $s_\epsilon$, respectively, so the two sides of the split give
\begin{equation}
    T(\epsilon)=\frac12[\epsilon\{2\Phi(r_\epsilon)-1\} +q_\epsilon\{1-2\Phi(s_\epsilon)\}].\label{eq:revised-regular-output-closed}
\end{equation}

For $J_Y=0$, $T=\frac12|\epsilon-q_\epsilon|$. This proves Corollary~\ref{cor:output-information-regularity}.

\subsection{Corollary~\ref{cor:matched-residual-perturbation}: Matched Residual Perturbation}

Assume $\mathbb E[A\mid X]=\mathbb E[A\mid Y]=0$ and $L=\theta A/\sqrt V$, with $\theta\in\mathbb R$. The first condition gives zero row sums for $W_\theta=\theta WA/\sqrt V$ on $\operatorname{supp}(P_X)$; the direction may be zero on unused symbols. The second gives $b=0$. Also, $k_X=\theta$, $J_{XY}=\theta^2$, and $S=\theta G$. Put $\Delta_\theta(z)=|\Phi(z)-\Phi(z-\theta)|$. Then $T=\Delta_\theta(z_\epsilon)/2$.

For $\theta\ne0$, the sign of $1-e^{\theta G-\theta^2/2}$ changes at $G=\theta/2$, and $e^{\theta g-\theta^2/2}\phi(g)=\phi(g-\theta)$. If $z_\epsilon\ge\theta/2$, the upper tail has a single sign, so its absolute integral is $\Delta_\theta(z_\epsilon)$. If $z_\epsilon<\theta/2$, the lower tail has a single sign and its contribution is subtracted from the full cost in \eqref{eq:revised-Gaussian-TV-identity}. Thus
\begin{align}
    D(\epsilon) &=2\Phi(|\theta|/2)-1-\Delta_\theta(z_\epsilon)/2, \qquad z_\epsilon<\theta/2, \label{eq:revised-matched-D-below}\\
    D(\epsilon) &=\Delta_\theta(z_\epsilon)/2, \qquad z_\epsilon\ge\theta/2. \label{eq:revised-matched-D}
\end{align}

Adding $T(\epsilon)=\Delta_\theta(z_\epsilon)/2$ to
\eqref{eq:revised-matched-D-below}--\eqref{eq:revised-matched-D} gives the two cases for $F$ in
Corollary~\ref{cor:matched-residual-perturbation}. They hold for either sign of $\theta$; if $\theta=0$, all terms vanish.

\bibliography{reference}
\bibliographystyle{IEEEtran}
\end{document}

%% file: preamble.tex
\usepackage[mathscr]{eucal}
\usepackage[cmex10]{amsmath}
\usepackage{epsfig,epsf,psfrag}
\usepackage{amssymb,amsthm,amsfonts,latexsym}
\usepackage{graphicx,bm,xcolor,url,overpic}

\usepackage{array}
\usepackage{verbatim}
\usepackage{bm}
\usepackage{algorithmic}
\usepackage{algorithm}
\usepackage{verbatim}
\usepackage{textcomp}
\usepackage{mathrsfs}
\usepackage{epstopdf}
\usepackage{bbm,cite}
\usepackage{hyperref}
\usepackage{tikz}
\usetikzlibrary{positioning}

\allowdisplaybreaks[4]

\usepackage{float}  

\ifCLASSOPTIONcompsoc
    \usepackage[caption=false, font=normalsize, labelfont=sf, textfont=sf]{subfig}
\else
\usepackage[caption=false, font=footnotesize]{subfig}
\fi
\usepackage{enumitem}

\newtheorem{theorem}{Theorem} 
\newtheorem{lemma}{Lemma}

\newtheorem{corollary}{Corollary}

\newtheorem{remark}{Remark}